\documentclass[sigconf, nonacm]{acmart}
\usepackage{pvldb}

\renewcommand\vldbdoi{XX.XX/XXX.XX}
\renewcommand\vldbpages{XXX-XXX}
\renewcommand\vldbavailabilityurl{https://github.com/remimorvan/de-bruijn-graphs-benchmark} 

\usepackage{tikz}
\usepackage{tikz-cd}

\usetikzlibrary{calc, positioning, arrows.meta, hobby, decorations.pathreplacing, decorations.markings, patterns, decorations.pathmorphing, fit, backgrounds, shapes, fadings}
\tikzfading[name=myfading, outer color=transparent!100, inner color=transparent!0]

\usetikzlibrary{automata}
\tikzset{
    initial text={},
    accepting/.style=accepting by double,
	every state/.style={minimum size=2em}
}

\usepackage[outline]{contour}
\contourlength{.9pt}
\makeatletter
\newcommand\labelhalo[1]{\contour{white}{#1}}
\newcommand\uselabelhalo{\let\pgfutil@firstofone\labelhalo}
\makeatother
\tikzset{
	digraph/.style={
		color=mBlack,
		node distance=9mm,
		font=\footnotesize,
		every label/.append style={font=\scriptsize, inner sep=1.5pt, execute at begin node=\uselabelhalo},
		every loop/.append style={min distance=5mm, looseness=7},
		loop right/.style={right, out=30, in=-30, loop},
		loop above/.style={above, out=120, in=60, loop},
		loop left/.style={left, out=210, in=150, loop},
		loop below/.style={below, out=-60, in=-120, loop}
	},
	vertex/.style={
		circle,
		draw=mBlack,
		line width=.8pt,
		inner sep=0pt,
		minimum size=3pt,
		label distance=0pt
	},
	edge/.style={
		-{Latex[length=4pt, round]},
		draw=mBlack,
		line width=.8pt,
		shorten >=1pt,
		shorten <=1pt
	},
	annotation/.style={
		font=\scriptsize\ttfamily,
		draw=mBlack,
		line width=.4pt,
		fill=white,
		rounded corners=1.5pt,
		inner sep=1.5pt,
		label distance=2pt
	}
}

\makeatletter
\pgfkeys{/tikz/bubble inset/.initial=.4}
\pgfdeclareshape{bivertex}{
	\inheritsavedanchors[from=rectangle]
	\inheritanchorborder[from=rectangle]
	\inheritbackgroundpath[from=rectangle]
	\inheritanchor[from=rectangle]{center}
	\inheritanchor[from=rectangle]{north}
	\inheritanchor[from=rectangle]{south}
	\inheritanchor[from=rectangle]{east}
	\inheritanchor[from=rectangle]{west}
	\inheritanchor[from=rectangle]{north east}
	\inheritanchor[from=rectangle]{north west}
	\inheritanchor[from=rectangle]{south east}
	\inheritanchor[from=rectangle]{south west}
	\savedmacro\bivertex@inset{\edef\bivertex@inset{\pgfkeysvalueof{/tikz/bubble inset}}}
	\anchor{inner east}{\bivertex@inner{1-\bivertex@inset}}
	\anchor{inner west}{\bivertex@inner{\bivertex@inset}}
}
\def\bivertex@inner#1{%
	\pgfmathsetmacro\bivertex@t{#1}%
	\southwest\pgf@xa=\pgf@x\pgf@ya=\pgf@y
	\northeast
	\pgf@y=.5\pgf@y\advance\pgf@y by .5\pgf@ya
	\advance\pgf@x by -\pgf@xa\pgf@x=\bivertex@t\pgf@x\advance\pgf@x by \pgf@xa}
\let\bivertex@curve@path\tikz@to@curve@path
\def\bivertex@sides#1#2#3#4{%
	\def\tikz@to@curve@path{%
		\pgfextra{\tikz@to@modify\tikztostart{#2}\tikz@to@modify\tikztotarget{#4}}%
		(\tikztostart) \bivertex@curve@path}%
	\pgfkeysalso{/tikz/out=#1, /tikz/in=#3}}
\makeatother
\tikzset{
	bivertex width/.initial=10.5pt,
	bivertex height/.initial=2.6pt,
	diagonal x distance/.initial=26pt,
	diagonal y distance/.initial=20pt,
	north east of/.style={above right=\pgfkeysvalueof{/tikz/diagonal y distance} and \pgfkeysvalueof{/tikz/diagonal x distance} of #1},
	north west of/.style={above left=\pgfkeysvalueof{/tikz/diagonal y distance} and \pgfkeysvalueof{/tikz/diagonal x distance} of #1},
	south east of/.style={below right=\pgfkeysvalueof{/tikz/diagonal y distance} and \pgfkeysvalueof{/tikz/diagonal x distance} of #1},
	south west of/.style={below left=\pgfkeysvalueof{/tikz/diagonal y distance} and \pgfkeysvalueof{/tikz/diagonal x distance} of #1},
	bivertex/.style={
		shape=bivertex,
		draw=mBlack,
		line width=.8pt,
		rounded corners=1pt,
		inner sep=0pt,
		minimum width=\pgfkeysvalueof{/tikz/bivertex width},
		minimum height=\pgfkeysvalueof{/tikz/bivertex height},
		label distance=0pt,
		label={[sign label, xshift=2.5pt]north west:$-$},
		label={[sign label, xshift=-2.5pt]north east:$+$}
	},
	sign label/.style={font=\tiny, inner sep=.5pt},
	highlight/.style={draw=#1, line width=2.5pt, opacity=.45, blend mode=multiply, line cap=round, line join=round},
	biedge/.style={
		draw=mBlack,
		line width=.8pt
	},
	pp/.code={\csname bivertex@sides\endcsname{0}{east}{180}{west}},
	pm/.code={\csname bivertex@sides\endcsname{0}{east}{0}{east}},
	mp/.code={\csname bivertex@sides\endcsname{180}{west}{180}{west}},
	mm/.code={\csname bivertex@sides\endcsname{180}{west}{0}{east}},
	pm loop/.style={pm, out=30, in=-30, min distance=5mm},
	mp loop/.style={mp, out=150, in=-150, min distance=5mm},
	pp loop/.style={to path={
		(\tikztostart.east) .. controls +(7pt, 0) and +(7pt, 0) .. ([yshift=5pt]\tikztostart.north)
		.. controls +(-7pt, 0) and +(-7pt, 0) .. (\tikztostart.west) \tikztonodes}},
	mm loop/.style={to path={
		(\tikztostart.west) .. controls +(-7pt, 0) and +(-7pt, 0) .. ([yshift=5pt]\tikztostart.north)
		.. controls +(7pt, 0) and +(7pt, 0) .. (\tikztostart.east) \tikztonodes}}
}
\newenvironment{bidigraph}[1][]{\begin{tikzpicture}[digraph, node distance=28pt, #1]}{\end{tikzpicture}}
\usepackage{pdftexcmds}
\makeatletter
\newif\ifbubble@flat
\tikzset{corner radius/.store in=\bubble@radius, corner radius=1.75pt, flat ends/.code={\bubble@flattrue}}
\newcount\bubble@count
\newwrite\bubble@out
\newif\ifbubble@started
\def\bubble@start{%
	\ifbubble@started\else
		\global\bubble@startedtrue
		\immediate\openout\bubble@out=\jobname.bubdat
		\makeatletter\InputIfFileExists{\jobname.bubtex}{}{\typeout{No file \jobname.bubtex.}}\makeatother
	\fi}
\newcommand\bubbleshape[4]{%
	\expandafter\gdef\csname bubble@md5@#1\endcsname{#2}%
	\expandafter\gdef\csname bubble@inside@#1\endcsname{#3}%
	\expandafter\gdef\csname bubble@border@#1\endcsname{#4}}
\def\bubble@m#1#2{\pgfpathmoveto{\pgfqpoint{#1pt}{#2pt}}}
\def\bubble@l#1#2{\pgfpathlineto{\pgfqpoint{#1pt}{#2pt}}}
\def\bubble@z{\pgfpathclose}
\def\bubble@pathtext{%
	\begingroup
		\def\pgfsyssoftpath@movetotoken##1##2{M ##1 ##2 }%
		\def\pgfsyssoftpath@linetotoken##1##2{L ##1 ##2 }%
		\def\pgfsyssoftpath@curvetosupportatoken##1##2{C ##1 ##2 }%
		\def\pgfsyssoftpath@curvetosupportbtoken##1##2{##1 ##2 }%
		\def\pgfsyssoftpath@curvetotoken##1##2{##1 ##2 }%
		\def\pgfsyssoftpath@closepathtoken##1##2{Z }%
		\xdef\bubble@text{\bubble@path}%
	\endgroup}
\newcommand\bubble[3][]{%
	\bubble@start
	\global\advance\bubble@count by 1
	\begin{scope}[on background layer, inner sep=3.5pt, #1]
		\path #3 \pgfextra{\pgfgetpath\bubble@path\global\let\bubble@path\bubble@path};
		\bubble@pathtext
		\pgfmathsetmacro\bubble@hw{\pgfkeysvalueof{/pgf/inner xsep}}%
		\pgfmathsetmacro\bubble@r{\bubble@radius}%
		\edef\bubble@line{\the\bubble@count\space\bubble@hw\space\bubble@r\space 0.6 \ifbubble@flat flat \fi\bubble@text}%
		\immediate\write\bubble@out{\bubble@line}%
		\edef\bubble@md5{\pdf@mdfivesum{\bubble@line}}%
		\edef\bubble@known{\ifcsname bubble@md5@\the\bubble@count\endcsname\csname bubble@md5@\the\bubble@count\endcsname\fi}%
		\ifnum\pdf@strcmp{\bubble@md5}{\bubble@known}=0
			\begin{pgfscope}
				\pgftransformreset
				\pgfsetfillcolor{#2!18}\pgfsetfillopacity{.75}%
				\csname bubble@inside@\the\bubble@count\endcsname
				\pgfseteorule\pgfusepath{fill}%
			\end{pgfscope}
			\begin{pgfscope}
				\pgftransformreset
				\pgfsetblendmode{multiply}\pgfsetfillcolor{#2!60}%
				\csname bubble@border@\the\bubble@count\endcsname
				\pgfseteorule\pgfusepath{fill}%
			\end{pgfscope}
		\else
			\typeout{Bubble \the\bubble@count: shape missing or out of date, rerun tools/bubbles.py}%
			\draw[#2!18, draw opacity=.75, line cap=round, line join=round, line width=2*\bubble@hw pt] #3;
			\begin{scope}[blend mode=multiply, transparency group]
				\draw[#2!60, blend mode=normal, line cap=round, line join=round, line width=2*\bubble@hw pt+1.2pt] #3;
				\draw[white, blend mode=normal, line cap=round, line join=round, line width=2*\bubble@hw pt] #3;
			\end{scope}
		\fi
	\end{scope}}
\makeatother

\usetikzlibrary{fit}
\usetikzlibrary{arrows.meta}
\tikzset{
    inode/.style={
        inner xsep=0pt,
	}
}
\usepackage{xcolor}

\definecolor{mOrange}{HTML}{F59200}
\definecolor{mPink}{HTML}{E91E63}
\definecolor{mPurple}{HTML}{9C27B0}
\definecolor{mBlue}{HTML}{2196F3}
\definecolor{mGreen}{HTML}{4CAF50}

\definecolor{mWhite}{HTML}{ffffff}
\definecolor{mLightGrey}{HTML}{cccccc}
\definecolor{mGrey}{HTML}{9e9e9e}
\definecolor{mDarkGrey}{HTML}{595959}
\definecolor{mBlack}{HTML}{2e2e2e}

\colorlet{maincolor}{mBlue!80!black}

\colorlet{KlDefn}{mPink!75!black}
\colorlet{KlCite}{mBlue!40!black} 
\colorlet{KlLink}{mBlue!40!black}
\colorlet{KlUrl}{mBlue!40!black} 
\colorlet{KlWarning}{mOrange!75!black}

\colorlet{m0}{mBlue} 
\colorlet{m1}{mPink}
\colorlet{m2}{mOrange}
\colorlet{m3}{mGreen}
\colorlet{m4}{mPurple}
\usepackage{mathcommand}
\usepackage[xcolor, hyperref, cleveref, notion, quotation, electronic]{knowledge}
\knowledgeconfigure{quotation, protect quotation={tikzcd}}
\knowledgeconfigure{diagnose line=true, diagnose bar=true}

\IfKnowledgePaperModeTF{
}{
    \knowledgestyle{intro notion}{color={KlDefn}, emphasize}
    \knowledgestyle{notion}{color={KlLink}}
    \hypersetup{
        colorlinks=true,
        breaklinks=true,
        linkcolor={KlLink}, 
        citecolor={KlCite}, 
        filecolor={KlLink}, 
        urlcolor={KlUrl}, 
    }
    \IfKnowledgeElectronicModeTF{
    }{
        \knowledgeconfigure{anchor point color={KlDefn}, anchor point shape=corner}
        \knowledgestyle{intro unknown}{color={KlWarning}, emphasize}
        \knowledgestyle{intro unknown cont}{color={KlWarning}, emphasize}
        \knowledgestyle{kl unknown}{color={KlWarning}}
        \knowledgestyle{kl unknown cont}{color={KlWarning}}
    }
}
\usepackage{mathtools} 
\usepackage{dutchcal} 
\usepackage{multirow} 

\newrobustcmd{\mimi}[1]{{\color{mPink}\itshape [Rémi] #1}}
\newrobustcmd{\ioio}[1]{{\color{mPink}\itshape [Iovka] #1}}
\newrobustcmd{\baba}[1]{{\color{mPink}\itshape [Bastien] #1}}
\newrobustcmd{\chacha}[1]{{\color{mPink}\itshape [Charles] #1}}
\newrobustcmd{\caca}[1]{{\color{mPink}\itshape [Camille] #1}}

\newcommand{\mcomment}[2]{{\color{mPink}\textbf{(#1)}}\footnote{\textbf{#1:} #2}}
\newrobustcmd{\ioiofn}[1]{\mcomment{Iovka}{#1}}

\newrobustcmd{\case}[1]{\noindent{\color{maincolor}\rule{0.73em}{0.73em}}~\textbf{#1}}
\newrobustcmd{\anonymized}[1]{{\color{mPink}\bfseries anonymized}}

\renewcommand{\emptyset}{\varnothing}

\renewcommand{\geq}{\geqslant}

\DeclareCaptionFont{boldmath}{\boldmath}
\newrobustcmd\decisionproblem[3]{
	\begin{center}
	\AP\fbox{%
	\begin{tabular}{rl}
	\multicolumn{2}{l}{#1} \\
	{\emph{Input}}: & \parbox[t]{.73\linewidth}{#2} \\
	{\emph{Question}}: & \parbox[t]{.73\linewidth}{#3}\\[.3em]
	\end{tabular}
	}
	\end{center}
}
\newrobustcmd{\DPfont}[1]{\normalfont{\scshape #1}}

\newrobustcmd\smashxrightarrow[1]{%
  	\raisebox{-.04em}{$%
		\xrightarrow{\smash{\raisebox{-.1em}{%
	  		\tiny{#1}%
		}}}%
  	$}%
}%
\newsavebox\squiglabelbox
\newrobustcmd\smashxrightsquigarrow[1]{%
	\sbox\squiglabelbox{\tiny{#1}}%
  	\raisebox{-.04em}{$%
		\overset{\smash{\raisebox{-.1em}{\usebox\squiglabelbox}}}{%
			\tikz[baseline=-.55ex]\draw[-{To[length=2.2pt, width=3.6pt]}, line width=.45pt,
				decorate, decoration={snake, amplitude=.55pt, segment length=3pt, post length=2.4pt}]
				(0, 0) -- ({max(\wd\squiglabelbox + .9em, 1.6em)}, 0);}%
  	$}%
}%
\newrobustcmd\smashxleftarrow[1]{%
	\raisebox{-.04em}{$%
		\xleftarrow{\smash{\raisebox{-.1em}{%
			\tiny{#1}%
		}}}%
	$}%
}%
\newrobustcmd\smashxleftrightarrow[1]{%
	\raisebox{-.04em}{$%
		\xrightleftharpoons{\smash{\raisebox{-.1em}{%
			\tiny{#1}%
		}}}%
	$}%
}%

\newif\ifmainstatement
\mainstatementfalse

\newrobustcmd\introinrestatable[1]{%
	\ifmainstatement%
		\intro{#1}%
	\else%
		\kl{#1}%
	\fi%
}

\newrobustcmd\introinrestatableopt[1]{%
	\ifmainstatement%
		\intro[#1]{#1}%
	\else%
		\kl[#1]{#1}%
	\fi%
}

\newenvironment{ai}{
  \section*{AI Disclosure Statement}
}{
}

\newrobustcmd\good[1]{\textcolor{mGreen}{#1}}
\newrobustcmd\bof[1]{\textcolor{mOrange}{#1}}
\newrobustcmd\bad[1]{\textcolor{mPink}{#1}}
\newrobustcmd\yes{\good{yes}}
\newrobustcmd\no{\bad{no}}

\ExplSyntaxOn
\NewDocumentCommand\valcol{m}{
	\tl_set:Nn \l_tmpa_tl {#1}
	\tl_remove_all:Nn \l_tmpa_tl {\,}
	\regex_match:nVTF { \A \d+ (\.\d*)? \Z } \l_tmpa_tl
		{
			\fp_compare:nNnTF {\l_tmpa_tl} > {100}
				{\bad{#1}}
				{\fp_compare:nNnTF {\l_tmpa_tl} > {10} {\bof{#1}} {\good{#1}}}
		}
		{\bad{#1}}
}
\ExplSyntaxOff

\newrobustcmd\defeq{\mathrel{\hat{=}}}
\newrobustcmd\?{\mathbf}
\newrobustcmd\+{\mathcal}

\newrobustcmd\card[1]{|#1|}
\newrobustcmd{\set}[1]{\{#1\}}
\newrobustcmd{\tup}[1]{\langle#1\rangle}

\newrobustcmd\N{\mathbb{N}} 
\newrobustcmd\Np{\N_{>0}} 
\newrobustcmd\Npp{\N_{>1}}
\knowledgenewrobustcmd\intInt[1]{\cmdkl{\lBrack} #1 \cmdkl{\rBrack}} 
\usepackage{bbm}

\knowledgenewrobustcmd\restr[2]{{
  #1 \cmdkl{\raisebox{-.1em}{$\vert$}{}_{#2}}
}}

\knowledgenewrobustcmd\pset[1]{\cmdkl{\wp(#1)}} 
\knowledgenewrobustcmd\psetp[1]{\cmdkl{\wp_+(#1)}} 

\knowledgenewrobustcmd\alphabet{\cmdkl{\mathbb{A}}}
\knowledgerenewmathcommand\k{\cmdkl{k}} 
\knowledgenewrobustcmd\contigs{\cmdkl{\textsf{Contigs}}}
\knowledgenewrobustcmd\first[1][\k-1]{\mathop{\cmdkl{\textsf{first}_{#1}}}}
\knowledgenewrobustcmd\last[1][\k-1]{\mathop{\cmdkl{\textsf{last}_{#1}}}}
\knowledgenewrobustcmd\rc[1]{\cmdkl{\overline{#1}}} 
\knowledgenewrobustcmd\rcs[1]{\cmdkl{\overline{#1}}} 

\usepackage{tabularx}

\knowledgenewrobustcmd\edge[1]{\mathrel{\cmdkl{\smashxrightarrow{\ensuremath{#1}}}}} 
\knowledgenewrobustcmd\bipath[1]{\mathrel{\cmdkl{\smashxrightsquigarrow{\ensuremath{#1}}}}} 

\knowledgenewrobustcmd\nodes[1]{\cmdkl{V(#1)}}
\knowledgenewrobustcmd\edges[1]{\cmdkl{E(#1)}}
\knowledgenewrobustcmd\colour{\mathop{\cmdkl{\textsf{colour}}}}
\knowledgenewrobustcmd\annot{\mathop{\cmdkl{\textsf{annot}}}}
\knowledgenewrobustcmd\block{\mathop{\cmdkl{B}}}

\newrobustcmd\NULL{\textsf{NULL}}

\knowledgenewrobustcmd\queryRBA{\cmdkl{\textsf{Reach}}}
\knowledgenewrobustcmd\querySB{\cmdkl{\textsf{SmplBubbles}}}
\knowledgenewrobustcmd\queryCP{\cmdkl{\textsf{ClrdPath}}}
\knowledgenewrobustcmd\queryBB{\cmdkl{\textsf{BiclrdBubbles}}}

\input{kl/basic.kl}
\input{kl/dbg.kl}
\input{kl/queries.kl}
\input{kl/engines.kl}

\begin{document}
\title{Benchmarking Topological Queries in Pangenome Graphs [Experiment, Analysis \& Benchmark]} 

\author{Rémi Morvan,\quad Iovka Boneva,\quad Charles Paperman,\quad Camille Marchet}
\email{remi.morvan@univ-lille.fr,\quad iovka.boneva@univ-lille.fr,\quad charles.paperman@univ-lille.fr,\quad camille.marchet@cnrs.fr}
\affiliation{%
  \institution{UMR9189 CRIStAL, Univ Lille, CNRS, Centrale}
  \city{F-59000 Lille}
  \country{France}
}
\renewcommand\vldbauthors{Rémi Morvan, Iovka Boneva, Charles Paperman, Camille Marchet}

\begin{abstract}
	Pangenome graphs represent the complete genomes of multiple individuals as annotated graphs.
	Their nodes represent nucleotide (A, C, G, T) sequences originating from the genomes. 
	Biological variations (e.g. substitutions, insertions, or deletions of nucleotides) manifest in these graphs as topological patterns, many of which involve paths with unbounded length.
	The large size of pangenome graphs calls for the use of database technology to process them, while the nature of the patterns requires expressive query languages.

	This work studies how database engines can be used to query these graphs. We identify biologically relevant patterns and express them in the most common query languages of relational and graph database engines (recursive SQL, SQL/PGQ, SPARQL, Cypher and Datalog). Additionally, we consider hybrid approaches that run graph algorithms on data stored in a database. For each technology, we discuss the schema choices that make the best use of it. Finally, we benchmark the performance of selected engines on real pangenomes of up to 40 million nodes and 2 billion nucleotides.

	While this work pinpoints the limitations of some query languages and engines we tested, our primary goal is to give the database community insight into the specific expressiveness and performance needed by the bioinformatics community.
\end{abstract}

\maketitle

\vldbtopmatter
\vspace{.3cm}
\par\case{Links.} This paper contains "knowledge" internal hyperlinks. Clicking on a "notion@@notice"
leads to its \AP""definition@notion@notice"".


\section{Introduction}
\label{sec:introduction}

Genomic data analysis has long relied on specialised algorithms that use sophisticated string-processing techniques and carefully designed data structures to solve well-defined problems such as sequence alignment efficiently.
More recently, advances in sequencing technologies have enabled the study of collections of genomes---a genome is the complete collection of DNA sequences in an individual---from individuals of the same species, giving rise to pangenomics~\cite{LiaoAsriEblerEtAl2023HumanPangenome}. 
Beyond single computational tasks, pangenomic analyses increasingly require combining several operations, relating genomic regions across individuals, and integrating additional information. 

Graphs have long played a central role in genome analysis~\cite{PevznerTangWaterman2001Eulerian,myers-string-graph-2005}. Compacted de Bruijn graphs~\cite{ChikhiLimassetMedvedev2016Compacting} efficiently represent large DNA sequence collections.
Their coloured variants~\cite{marchet21} also record which genomes contain each sequence, supporting pangenome analysis.

Bioinformatics tools typically support a fixed set of operations on these efficient structures. Combining them into more complex analyses often requires custom code or multi-step pipelines~\cite{CraccoTomescu2023GGCAT,AlankoVuohtoniemiMaklinEtAl2023Themisto}.
This contrasts with the database approach, where declarative query languages provide a common framework for expressing and composing operations independently of their execution strategies.
Database management systems are then in charge of constructing optimised evaluation plans for the resulting queries.

Database approaches include declarative queries over ordered data~\cite{SeshadriLivnyRamakrishnan1996SequenceDatabase}, operators for biological sequences~\cite{TataPatelFriedmanEtAl2006BiologicalSequences,BriggsLiuNiEtAl2005MSQL}, relational models for $k$-mers~\cite{GreenfieldRohm2013Kmer}, and queries over genomic intervals, variants, and annotations such as the protein a gene encodes~\cite{KozanitisHeibergVargheseEtAl2014GenomeQueryLanguage,MasseroliPinoliVencoEtAl2015GenoMetric,GudbjartssonEtAl2016GORpipe}. 
Yet, little attention has been paid to how compositional pangenomic queries are evaluated over de Bruijn graphs or other graph models.

Paired with de Bruijn graphs, graph database systems are natural candidates for supporting genomic analysis. 
Graph query languages provide generic mechanisms for expressing structural patterns, traversals, and combinations of graph operations. 

Yet even expressible queries can be costly to evaluate. Biological de Bruijn graphs differ in structure from many graphs commonly considered in database research, and pangenomic queries combine graph navigation with constraints on annotations across genomes.

In this paper, we investigate de Bruijn graphs built from nucleotide sequences as a workload for database systems (\Cref{sec:model,sec:data}). 
We focus on representative pangenomic queries (\Cref{sec:queries}), examine their expression in relational and graph query languages, and study their evaluation by existing engines (\Cref{sec:engines}). Our goal is to better understand the performance of these engines and the expressiveness of their languages, and to identify the limitations of their evaluation strategies (\Cref{sec:plan-reachability}). We then present the results (\Cref{sec:results}) and conclude with an overview
of the strengths and weaknesses of each database technology
for the task of querying "pangenome graphs" (\Cref{sec:discussion}).

Beyond the benchmarks, we identify pangenomics as an underexplored database application whose large, structured graphs motivate further optimisation of query engines and languages.



\section{From Pangenomes to Graphs}
\label{sec:model}
This section introduces the data structure we want to query, namely pangenome graphs. 

\subsection{de Bruijn Graphs}

An individual's \AP""genome"" comprises one or more nucleotide sequences over the alphabet $\intro*\alphabet \defeq \{A,T,G,C\}$. Sequencing produces fragments of the original sequences that can overlap or contain errors. Assembly algorithms combine these fragments into a set $\intro*\contigs$ of ""contigs""---non-empty words $u \in \alphabet^+$ that together may cover only part of the genome but remain the best representation we have.\footnote{For instance, the first chromosome of the human reference genome GRCh38 \cite{SchneiderGravesLindsayHoweEtAl2017GRCh38} has 76 "contigs", which span about 93\% of the chromosome. One reason we are not able to obtain a single contig corresponding to the original sequence is that DNA is inherently repetitive, and reads obtained from sequencing only span a small part of the sequence. These repetitions imply that, when reconstructing the genome, we are sometimes faced with multiple continuations, and have no choice but to stop extending the contig there.}

We use the "de Bruijn graph", a standard representation of genomic sequences in bioinformatics, defined as follows.
Fix \AP$\intro*\k \in \Npp$, and a set $\contigs \subseteq \alphabet^{\geq \k}$ of "contigs" of length at least $\k$.
A \AP""$\k$-mer"" from $\contigs$ is a word $w \in \alphabet^{\k}$ of length $\k$ that appears as a (contiguous) subword of some contig in $\contigs$. 
%
Given $u \in \alphabet^{\geq \k}$, let \AP$\intro*\first(u)$ (resp. \AP$\intro*\last(u)$) be the subword of $u$ consisting of its first (resp. last) $\k-1$ letters.
The \AP""de Bruijn graph""---or \reintro{DBG} for short---of $\contigs$, of parameter $\k$, is the directed graph whose vertices are all the "$\k$-mers" from $\contigs$, and whose edges are all pairs $\tup{u,v}$ "st" $\last(u) = \first(v)$.

\begin{figure}
	\centering
	\includegraphics{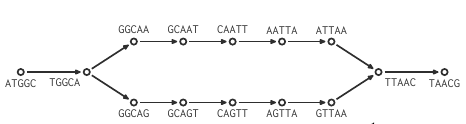}
	\caption{The "de Bruijn graph" of the set of two "contigs"
	\texttt{ATGGCAATTAAC} and \texttt{TGGCAGTTAACG} for $\k=5$.}
	\label{fig:example-dbg}
\end{figure}

\Cref{fig:example-dbg} presents an example of a "DBG" over a set of two "contigs"\\
\indent\hspace{2em}\texttt{ATGGCAATTAAC}, and\\
\indent\hspace{2em}\hphantom{\texttt{X}}\texttt{TGGCAGTTAACG}.

\begin{figure}
	\centering
	\includegraphics{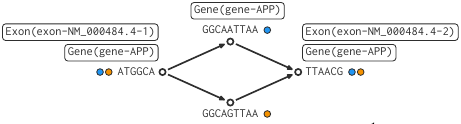}
	\caption{A "compacted coloured de Bruijn graph" of the set of two "contigs"
	\texttt{ATGGCAATTAAC} and \texttt{TGGCAGTTAACG} for $\k=5$, with "colours" materialised by coloured circles, and "annotations" given by boxed text next to the nodes.}
	\label{fig:example-compacted-coloured-dbg}
\end{figure}

Note that, by definition, the "de Bruijn graph" of a single "contig" $u$ is a directed path if no $(\k-1)$-mer is repeated inside $u$, and contains cycles otherwise.
Branching inside the "DBG" hence occurs when two "contigs" share $(\k-1)$-mers, as in \Cref{fig:example-dbg}, or when a $(\k-1)$-mer is repeated within the same contig.
Therefore, a "DBG" is a compressed over-approximation of a set of contigs: compressed because $\k$-mers are shared between contigs; over-approximation in the sense that different sets of contigs can yield the same DBG.
The DBG can be further compacted by collapsing \AP""maximal non-branching paths"".
These are paths $u_1 \to u_2 \to \hdots \to u_n$ in the graph, with $n\in \Np$,
"st" for all $1 < i \le n$, $u_i$ has no other incoming edge than $u_{i-1} \to u_i$, and for all $1 \le i < n$, $u_i$ has no other outgoing edge than $u_i \to u_{i+1}$, and which are maximal for these properties: they cannot be extended into a longer path with the same properties.
The \AP""compacted de Bruijn graph"" is the directed graph obtained from the "de Bruijn graph" by replacing each "maximal non-branching path" by a single node, identified by the word
obtained by \emph{compacting} its "$\k$-mers"~\cite{KhanDhulipalaPandeyEtAl2025Cuttlefish,CraccoTomescu2023GGCAT,ChikhiLimassetMedvedev2016Compacting}. This word is called
a \AP""unitig"", and has size at least $\k$ \cite{ChikhiLimassetMedvedev2016Compacting}.
The "compacted@@DBG" version of the DBG of \Cref{fig:example-dbg}
is depicted in \Cref{fig:example-compacted-coloured-dbg}. 
A "compacted@@DBG" graph still has the property that there is an edge from the $u$-"unitig" to the $v$-"unitig" if and only if $\last(u) = \first(v)$.

A "de Bruijn graph" can be constructed from the set of contigs of a single individual (in this case, it represents the genome of the individual), or from the union of contigs of several individuals (hence called a \AP""pangenome"") \cite{AndreaceLechatDufresneEtAl2023PangenomeGraphs,KarasikovMustafaDanciuEtAl2025PetabaseSearch,ChikhiDufresneMedvedev2024PopulationPangenome,DegardinsPapermanMarchet2026Vizitig}.
To keep track of the origin of each unitig,
we associate with it the list of all genomes in which it
is present.
Furthermore, "unitigs" can carry biological information such as the gene to which they belong:
this is achieved using \AP""annotations"". 
Formally, we assume a finite set of \AP""colours""---one colour representing one genome---and a finite set of annotations.
A \AP""compacted coloured de Bruijn graph"" is then a "compacted de Bruijn graph" in which every "unitig" has an associated \emph{non-empty} set of "colours", and a possibly empty set of "annotations".
Such a graph is depicted in \Cref{fig:example-compacted-coloured-dbg}.

\subsection{Bidirected Graphs}

We saw that paths in directed de Bruijn graphs represent genetic (sub-)sequences. 
 DNA, however, has two strands, with each nucleotide paired with its complement on the opposite strand.
 In practice, a DNA ``sequence'' is a \emph{pair} $\tup{u, \rc{u}}$ of words of $\alphabet^{+}$, where $\rc{u}$ is the ""reverse complement"" of $u$. 
More formally, for $u = u_1 \cdots u_n$, \AP$\intro*\rc{u} \defeq \rc{u_n} \cdots \rc{u_1}$ where $\rc{\,\cdot\,}$ is defined on letters to be the map that switches $A$ with $T$ and $G$ with $C$.
Both strands must be represented in the graph.
In practice sequencing reads can come indistinguishably from either strand, and the two possibilities are indistinguishable from the read alone. So a sequence and its "reverse complement" are often treated as equivalent. Bidirected "de Bruijn graphs" capture this equivalence by representing both orientations compactly.
In what follows, we define general bidirected graphs, which can be easily extended to bidirected de Bruijn graphs.

A ""bidirected graph"" $\+G$ consists of a set of nodes \AP$\intro*\nodes{\+G}$, together with a set of ""bidirected edges"" \AP$\intro*\edges{\+G}$ of the form $\tup{u, v, s, t}$, where $u$ and $v$ are nodes, and $s$ and $t$ are elements of $\set{+, -}$, called \AP""signs"". We call $s$ (resp. $t$) the ""left sign""
(resp. ""right sign"") of the edge. We denote by \AP $u \intro*\edge{st} v$ such a quadruple.
We moreover require that a quadruple $u \edge{st} v$ is a "bidirected edge" of the graph if, and only if, $v \edge{\rcs{t} \rcs{s}} u$ is a "bidirected edge" of the graph, where $\intro*\rcs{\,\cdot\,}$ permutes $+$ and $-$.
A \AP""bidirected path"" is then a sequence
\[
	u_0 \edge{s_1t_1} u_1 \edge{s_2t_2} \cdots \edge{s_nt_n} u_n,
\]
where for every $i \in \lBrack 1, n-1\rBrack$, $t_i = s_{i+1}$.
The \reintro{left sign} (resp. \reintro{right sign}) of this path is defined
as $s_1$ (resp. $t_n$) whenever $n \geq 1$.
We denote by \AP$u \intro*\bipath{s t} v \in \+G$ the existence in $\+G$ of a non-empty 
"bidirected path" from $u$ to $v$ with "left sign" $s$ and "right sign" $t$.
By a straightforward induction, $u \bipath{s t} v \in \+G$
"iff" $v \bipath{\rcs{t} \rcs{s}} u \in \+G$.

In bidirected de Bruijn graphs, the signs handle the strand information, and a "bidirected path" is one that does not jump from one strand to the other: "eg" entering a $\k$-mer with a $+$-sign means that the $\k$-mer itself is used, not its reverse complement, therefore we must leave it with a $+$-sign as well.

\begin{figure}
	\centering
	\includegraphics{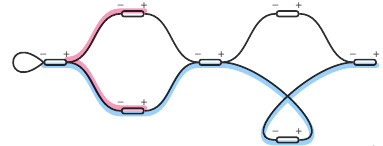}
	\caption{An example of a "bidirected graph", together with a "bidirected path" (in blue) and a walk that is not a "bidirected path" (in red).}
	\label{fig:example-bidirected-graph}
\end{figure}
The graphical depiction of "bidirected graphs" is slightly tricky:
to get an intuitive and biologically relevant depiction of "bidirected paths", we use a ``complementing'' trick. First, we draw nodes as one-dimensional objects, namely horizontal rectangles (of negligible height).
We call the left side of the node its $-$-pole, and its right side the $+$-pole, and then draw a "bidirected edge" $u \edge{st} v$
as leaving the $s$-pole of $u$, and entering the $\rcs{t}$-pole of $v$---notice that $t$ was complemented. "Bidirected paths" then 
correspond to paths that, whenever they enter a node through a pole,
leave it through the opposite pole.\footnote{To be compared with the condition that $t_i = s_{i+1}$.}
The symmetry property on "bidirected edges"
implies that edges can be drawn undirected in our representation.%
An example of a "bidirected graph" is depicted in
\Cref{fig:example-bidirected-graph}.
For instance, the undirected self-loop in the graphical representation of the graph actually corresponds to
a directed self-loop $\edge{-+}$ in $\edges{\+G}$.

To be able to capture the bidirected variant of the "compacted coloured de Bruijn graph",
we define a ""coloured bidirected graph"" to be a "bidirected graph" equipped with the following information:
\begin{itemize}
	\item an injection from nodes to unordered pairs of the form $\set{u, \rc{u}}$ for $u \in \alphabet^{\geq \k}$. We represent this pair by its lexicographically smaller element, and so we assume "wlog" that $\nodes{\+G} \subseteq \alphabet^{\geq \k}$;
	\itemAP a finite set $C$ of elements called "colours", together with a map $\intro*\colour$ mapping every node of $\nodes{\+G}$ to a non-empty subset of $C$;
	\itemAP a finite set $A$ of elements called "annotations", together with a map $\intro*\annot$ mapping every node of $\nodes{\+G}$ to a subset of $A$.
\end{itemize}
The \AP""basepair length"" of a "bidirected path"
\[
	u_0 \edge{s_1t_1} u_1 \edge{s_2t_2} \cdots \edge{s_nt_n} u_n
\]
of a "coloured bidirected graph"
is defined as 
$|u_0| + \sum_{i=1}^n (|u_i| - (\k-1)) = (\sum_{i=0}^n |u_i|) - n (\k-1)$. The subtracted term accounts for the $\k-1$ letters repeated between the end of a "unitig" and the start of its successor.

\section{Queries}
\label{sec:queries}

\begin{figure*}[tp]
\centering
\begingroup
\fontsize{9pt}{11pt}\selectfont
\raggedright

\newcommand{\queryfigdiamond}[5][.85]{%
  \begin{bidigraph}
    \node[bivertex] (u) at (0,0) {};
    \node[bivertex, #2] (x) at (2,#1) {#3};
    \node[bivertex, #2] (y) at (2,-#1) {#4};
    \node[bivertex] (w) at (4,0) {};
    \draw[biedge]
      (u) to[pp] (x) (x) to[pp] (w)
      (u) to[pp] (y) (y) to[pp] (w);
    #5
  \end{bidigraph}%
}
\newcommand{\queryfighighlight}[2]{%
  \draw[highlight=#1]
    (u) to[pp] (#2) (#2.west) -- (#2.east) (#2) to[pp] (w);
}
\newcommand{\queryfigends}[1]{%
  \draw[highlight=#1] (u.west) -- (u.east) (w.west) -- (w.east);
}
\newcommand{\queryfigpanel}[3]{%
  \noindent
  \begin{minipage}[c]{.40\linewidth}
    \resizebox{\linewidth}{!}{%
      \setlength{\fboxsep}{8pt}%
      \setlength{\fboxrule}{0pt}%
      \fbox{#1}%
    }
  \end{minipage}\hfill
  \begin{minipage}[c]{.57\linewidth}
    \raggedright
    \fontsize{8pt}{9.5pt}\selectfont
    \textbf{Biological example.}\par
    #2\par\smallskip
    \textbf{Biological interest.}
    #3
  \end{minipage}\par
}

\noindent\textbf{(a) Reachability Between Annotations}\par\vspace{1.5mm}
\queryfigpanel{%
  \begin{bidigraph}
    \node[bivertex] (u) at (0,0) {};
    \node[bivertex] (x1) at (.8,1.35) {};
    \node[bivertex] (x1a) at (1.4,1.8) {};
    \node[bivertex] (x1b) at (1.4,.9) {};
    \node[bivertex] (x2) at (2,1.35) {};
    \node[bivertex] (x2a) at (2.6,1.8) {};
    \node[bivertex] (x2b) at (2.6,.9) {};
    \node[bivertex] (x3) at (3.2,1.35) {};
    \node[bivertex] (y) at (2,-.8) {};
    \node[bivertex] (w) at (4,0) {};
    \draw[biedge]
      (u) to[pp] (x1)
      (x1) to[pp] (x1a) (x1a) to[pp] (x2)
      (x1) to[pp] (x1b) (x1b) to[pp] (x2)
      (x2) to[pp] (x2a) (x2a) to[pp] (x3)
      (x2) to[pp] (x2b) (x2b) to[pp] (x3)
      (x3) to[pp] (w)
      (u) to[pp] (y) (y) to[pp] (w);
    \node[font=\scriptsize, below=5pt of u] {$u$};
    \node[font=\scriptsize, below=5pt of w] {$w$};
    \draw[decorate, decoration={brace, amplitude=3pt}]
      ([yshift=10pt]u.north west) -- ([yshift=10pt]u.north east)
      node[midway, annotation, above=5pt, xshift=-20pt] {$a_{\mathrm{src}}$: exon 44};
    \draw[decorate, decoration={brace, amplitude=3pt}]
      ([yshift=10pt]w.north west) -- ([yshift=10pt]w.north east)
      node[midway, annotation, above=5pt, xshift=20pt] {$a_{\mathrm{tgt}}$: exon 46};
    \draw[decorate, decoration={brace, amplitude=3pt}]
      ([yshift=10pt]x1.west |- x1a.north) -- ([yshift=10pt]x3.east |- x2a.north)
      node[midway, annotation, above=5pt] {$b\in B$: exon 45};
    \foreach \v in {x1,x2,x3}
      \node[font=\scriptsize, below=4pt of \v] {$\times$};
    \node[font=\scriptsize, below=5pt of y] {deletion junction};
  \end{bidigraph}
}{%
  In a gene that encodes a protein, \href{https://www.genome.gov/genetics-glossary/Exon}{exons}
  are the segments retained in its RNA message, which the cell uses to make the protein.\par
  Therefore, exons and genes are usual annotations of DNA.
  The lower unitig contains DNA spanning the deletion junction, which joins the regions carrying exons 44 and 46 after exon 45 is lost.
}{%
  Exon loss can alter the protein produced by a gene. 
  Searching for connections that bypass an annotated exon can flag candidate genomic deletions.
  For instance, deletion of the \emph{DMD} gene exon 45 was a frequently reported deletion in Duchenne myopathy \cite{bladen-treatnmd-2015}.
}
\smallskip
\noindent{\color{mLightGrey}\rule{\linewidth}{.3pt}}\par\smallskip
\noindent\textbf{(b) Simple Bubbles}\par\vspace{1.5mm}
\queryfigpanel{%
  \queryfigdiamond[.85]{minimum width=18pt, minimum height=10pt}
    {\scriptsize\texttt{C}}{\scriptsize\texttt{T}}{%
    \node[font=\scriptsize, left=5pt of u] {$u$};
    \node[font=\scriptsize, right=5pt of w] {$w$};
    \node[font=\scriptsize, above=5pt of x] {$v$};
    \node[font=\scriptsize, below=5pt of y] {$v'$};
  }
}{%
  The schematic upper and lower routes come from the maternal and paternal chromosome copies of the \emph{same individual}. They differ at one base:\par\smallskip
  \begingroup
  \setlength{\tabcolsep}{1.5pt}
  \renewcommand{\arraystretch}{1.4}
  \begin{tabular}{@{}l@{\quad}ccc@{}}
    Maternal ($v$) & \texttt{GAA} & \fbox{\texttt{C}} & \texttt{TGA} \\
    Paternal ($v'$) & \texttt{GAA} & \fbox{\texttt{T}} & \texttt{TGA}
  \end{tabular}
  \endgroup
}{%
  Finding differences between chromosome copies helps catalogue inherited variation.
  For instance, differences at a single DNA base are associated with perceiving a soapy taste in coriander \cite{eriksson-coriander-2012}.
}
\smallskip
\noindent{\color{mLightGrey}\rule{\linewidth}{.3pt}}\par\smallskip
\noindent\textbf{(c) Bicoloured Bubbles}\par\vspace{1.5mm}
\queryfigpanel{%
  \begin{bidigraph}
    \node[bivertex] (u) at (0,0) {};
    \node[bivertex] (xL) at (.8,1) {};
    \node[bivertex] (x1a) at (1.4,1.4) {};
    \node[bivertex] (x1b) at (1.4,.6) {};
    \node[bivertex] (x) at (2,1) {};
    \node[bivertex] (x2a) at (2.6,1.4) {};
    \node[bivertex] (x2b) at (2.6,.6) {};
    \node[bivertex] (xR) at (3.2,1) {};
    \node[bivertex] (yL) at (1,-1) {};
    \node[bivertex] (yAlt) at (2,-.6) {};
    \node[bivertex] (y) at (2,-1.4) {};
    \node[bivertex] (yR) at (3,-1) {};
    \node[bivertex] (w) at (4,0) {};
    \draw[biedge]
      (u) to[pp] (xL)
      (xL) to[pp] (x1a) (x1a) to[pp] (x)
      (xL) to[pp] (x1b) (x1b) to[pp] (x)
      (x) to[pp] (x2a) (x2a) to[pp] (xR)
      (x) to[pp] (x2b) (x2b) to[pp] (xR)
      (xR) to[pp] (w)
      (u) to[pp] (yL)
      (yL) to[pp] (yAlt) (yAlt) to[pp] (yR)
      (yL) to[pp] (y) (y) to[pp] (yR)
      (yR) to[pp] (w);
    \foreach \n in {u,w}{%
      \draw[highlight=mBlue]
        ([xshift=-1pt, yshift=1.5pt]\n.west) -- ([xshift=1pt, yshift=1.5pt]\n.east);
      \draw[highlight=mOrange]
        ([xshift=-1pt, yshift=-1.5pt]\n.west) -- ([xshift=1pt, yshift=-1.5pt]\n.east);
    }
    \draw[highlight=mBlue]
      (u) to[pp] (xL)
      (xL) to[pp] (x1a) (x1a) to[pp] (x)
      (xL) to[pp] (x1b) (x1b) to[pp] (x)
      (x) to[pp] (x2a) (x2a) to[pp] (xR)
      (x) to[pp] (x2b) (x2b) to[pp] (xR)
      (xR) to[pp] (w);
    \foreach \n in {xL,x1a,x1b,x,x2a,x2b,xR}
      \draw[highlight=mBlue] (\n.west) -- (\n.east);
    \draw[highlight=mOrange]
      (u) to[pp] (yL)
      (yL) to[pp] (yAlt) (yAlt) to[pp] (yR)
      (yL) to[pp] (y) (y) to[pp] (yR)
      (yR) to[pp] (w);
    \foreach \n in {yL,yAlt,y,yR}
      \draw[highlight=mOrange] (\n.west) -- (\n.east);
    \node[font=\scriptsize, below=5pt of u] {$u$};
    \node[font=\scriptsize, below=5pt of w] {$v$};
    \node[font=\scriptsize, above=18pt of u] {$\{c,c'\}$};
    \node[font=\scriptsize, above=18pt of w] {$\{c,c'\}$};
    \node[font=\scriptsize, text=mBlue!70!black] at (2,.4) {$\{c\}$};
    \node[font=\scriptsize, text=mOrange!70!black] at (2,-.1) {$\{c'\}$};
  \end{bidigraph}
}{%
  Consider a genomic region in two individuals. Blue
  (\textcolor{mBlue!70!black}{$c$}) denotes individual 1, and orange
  (\textcolor{mOrange!70!black}{$c'$}) denotes individual 2.
  For each individual, the same colour is used for both the paternal and maternal
  chromosome copies.\par
  Between the shared endpoints $u$ and $v$, the blue and orange routes illustrate
  differences between individuals (\emph{inter-individual variation}).
  The smaller bubbles within each colour illustrate differences between an
  individual's paternal and maternal chromosome copies (\emph{intra-individual variation}).
}{%
  Extracting these patterns from a genomic region helps catalogue variation within and between individuals \cite{LiaoAsriEblerEtAl2023HumanPangenome}.
  This regional view allows several variable sites to be studied together, including
  regions where the individuals have different numbers of internal bubbles.
}
\par
\endgroup
\caption{Biological motivations and examples for each query.
(a) A genomic deletion connecting annotated protein-coding regions.
(b) A single-base difference between the chromosome copies of one individual.
(c) Variation between two individuals and between each individual's paternal and maternal chromosome copies within a genomic region.}
\label{fig:query-examples}
\end{figure*}

In pangenome graphs, variations within and between individuals translate into local subgraphs, some of which have been defined and characterised, with linear-time algorithms to find all of them in a given graph \cite{SenaPolitovMoumardEtAl2026Bubbles}.
We define three structures of interest and the associated queries; Figure~\ref{fig:query-examples} illustrates them, together with their biological motivations.
Throughout this section, we fix a "coloured bidirected graph" $\+G = \tup{\nodes{\+G}, \edges{\+G}, \colour, \annot}$.

\subsection{Reachability Between Annotations}

The \AP""reachability between annotations query"", also called \reintro{constrained reachability},
is parametrised by two "annotations" $a_{\textsf{src}}, a_{\textsf{tgt}} \in A$ and a set \AP$\intro*\block \subseteq A$ of \AP""blocking annotations"".
It asks for the minimal "basepair length" of a "bidirected path" from a node "annotated" with $a_{\textsf{src}}$ to a node "annotated" with $a_{\textsf{tgt}}$,
"st" no internal node is "annotated" by an element of $\block$.

Formally, we denote by \AP$\queryRBA$ this query, whose semantics is defined as follows:
\[
	\begin{aligned}
		& \lBrack \intro*\queryRBA \rBrack^{\+G}_{a_{\textsf{src}},a_{\textsf{tgt}},\block} \defeq \min{\bigl\{} \\
		& \quad \text{"basepair\_length"}(\rho) \;\big\vert\;
			\rho = (u_0 \edge{s_1t_1} u_1 \edge{s_2t_2} \cdots \edge{s_nt_n} u_n) \in \+G, \\
		& \quad n \geq 0,\; a_{\textsf{src}} \in \annot(u_0),\; a_{\textsf{tgt}} \in \annot(u_n),\;\text{and} \\
		& \quad \forall i \in \lBrack 1,n-1\rBrack,\; \annot(u_i) \cap \block = \emptyset
		\bigr\},
	\end{aligned}
\]
with the convention that $\min{\emptyset} \defeq \emptyset$. The semantics of this query is always an element of $\N\cup\set{\emptyset}$.

\subsection{Simple Bubbles}

The \AP""simple bubble query"" over $\+G$ asks for all quadruples of nodes $\tup{u, w, v, v'}$ such that there are "bidirected paths"
\[
u \edge{rs} v \edge{st} w
\;\text{and}\;
u \edge{rs'} v' \edge{s't} w
\]
where $|v| = |v'| = 2\k-1$.
Since this query is symmetric in $u$ and $w$, and in $v$ and $v'$, we avoid repetitions in the output by requiring $u \preccurlyeq w$ and $v \prec v'$, where $\preccurlyeq$ is a total order on the nodes---in practice, the order on their ids---and $\prec$ is its strict part.
We moreover ask that the pairs
$\tup{u,r}$, $\tup{w,t}$, $\tup{v,s}$ and $\tup{v',s'}$, each made of a node and a "sign@signs", be pairwise distinct.

Formally, given a total order $\preccurlyeq$, we define \AP$\querySB$ as follows:
\[
	\begin{aligned}
		& \lBrack \intro*\querySB \rBrack^{\+G}_{\preccurlyeq} \defeq \bigl\{ \tup{u, w, v, v'} \in \nodes{\+G}^4 \;\big\vert\; \\
		& \quad \exists r, s, s', t \in \set{+,-},\; |v| = |v'| = 2\k-1, \\
		& \quad (u \edge{rs} v \edge{st} w) \in \+G,\,
		(u \edge{rs'} v' \edge{s't} w) \in \+G, \\
		& \quad u \preccurlyeq w,\; v \prec v',\; \text{and } |\set{\tup{u,r},\tup{w,t},\tup{v,s},\tup{v',s'}}|=4
		\bigr\}.
	\end{aligned}
\]
The semantics of this query is always a set of quadruples of nodes of $\+G$.

\subsection{Bicoloured Bubbles}

Given two "colours" $c \neq c' \in C$, a \AP""bicoloured bubble"" in $\+G$ consists of
two nodes $u$ and $v$ (called source and target) and two internally node-disjoint "bidirected paths" "st":
\begin{itemize}
	\item both paths start at the source and end at the target,
	\item the "left sign" and "right sign" of both "bidirected paths" coincide,
	\item the source and target both have "colours" $c$ and $c'$,
	\item the internal nodes of the first path all have "colour" $c$, but none of them has colour $c'$,
	\item the internal nodes of the second path all have "colour" $c'$, but none of them has colour $c$, and
	\item at least one of the two paths is not a single "edge@bidirected edge"---otherwise, every "bidirected edge" between two nodes having both colours would form a bubble.
\end{itemize}

Notice that, for two fixed nodes $u$ and $v$,
if $\rho_1, \hdots, \rho_p$ denote all $c$-coloured non-trivial paths from $u$ to $v$
whose internal nodes are not $c'$-coloured,
and if $\rho'_1, \hdots, \rho'_{p'}$ denote all $c'$-coloured non-trivial paths from $u$ to $v$ whose internal nodes are not $c$-coloured, then every pair $\tup{\rho_i, \rho'_j}$ defines a "bicoloured bubble", provided that their signs match.
This essentially follows from the fact that $c \neq c'$ implies that a $c$-coloured
path whose internal nodes are not $c'$-coloured is necessarily internally node-disjoint
from any $c'$-coloured path.
Hence, the number of such bubbles can be quadratic in the number of such paths.
To keep the output small, our query does not return pairs of paths but
both endpoints $u$ and $v$, a colour $d \in \set{c,c'}$, and
a $d$-coloured path whose internal nodes are not $\bar d$-coloured, where $\set{d, \bar d} = \set{c, c'}$.
As for the "simple bubble query", we require $u \prec v$.

Formally, given "colours" $d \neq d'$, a "bidirected path"
\[
	\rho = (u_0 \edge{s_1t_1} u_1 \edge{s_2t_2} \cdots \edge{s_nt_n} u_n)
\]
is a \AP""$(d,d')$-coloured path"" if $n \geq 1$, $d \in \colour(u_i)$ for every $i \in \lBrack 0, n\rBrack$,
and $d' \notin \colour(u_i)$ for every $i \in \lBrack 1, n-1\rBrack$.
Given "colours" $c \neq c'$ and a total order $\preccurlyeq$ on the nodes,
we then define the \AP""bicoloured bubble query"" as
\[
	\begin{aligned}
		& \lBrack \intro*\queryBB \rBrack^{\+G}_{c,c',\preccurlyeq} \defeq \bigl\{ \\
		& \quad \tup{u_0, u_n, d, \rho} \;\big\vert\; d \in \set{c, c'},\; u_0 \prec u_n, \\
		& \quad \rho = (u_0 \edge{s_1t_1} \cdots \edge{s_nt_n} u_n) \text{ is a "$(d,\bar d)$-coloured path@$(d,d')$-coloured path"}, \\
		& \quad \exists \rho' = (u'_0 \edge{s'_1t'_1} \cdots \edge{s'_mt'_m} u'_m) \text{ a "$(\bar d,d)$-coloured path@$(d,d')$-coloured path"}, \\
		& \quad u'_0 = u_0,\; u'_m = u_n,\; s'_1 = s_1,\; t'_m = t_n, \text{and } n \geq 2 \text{ or } m \geq 2
		\bigr\}.
	\end{aligned}
\]

\section{Datasets}
\label{sec:data}

\begin{table}[htbp]
  \centering
  \caption{Reference genomes and data sources for the four collections.}
  \label{tab:genome-access}
  \small
  \setlength{\tabcolsep}{3pt}
  \begin{tabularx}{\columnwidth}{@{}
    >{\raggedright\arraybackslash}p{.40\columnwidth}
    >{\raggedright\arraybackslash}X@{}}
    \hline
    \textbf{Collection / reference} & \textbf{Other genomes and studies} \\
    \hline
    \textbf{SARS-CoV-2}\newline
    Wuhan-Hu-1~\cite{WuZhaoYuEtAl2020Coronavirus}\newline
    \href{https://www.ncbi.nlm.nih.gov/nuccore/NC_045512.2}{\texttt{NC\_045512.2}}
    & GenBank accessions in \texttt{genomes.tsv.gz}, via
      \href{https://www.ncbi.nlm.nih.gov/datasets/docs/v2/api/rest-api/}{NCBI Datasets}~\cite{Nawrocki2023GenBank}. \\[.4ex]

    \textbf{Human}\newline
    GRCh38 (no ALT)~\cite{SchneiderGravesLindsayHoweEtAl2017GRCh38}\newline
    \href{https://ftp.ncbi.nlm.nih.gov/genomes/all/GCA/000/001/405/GCA_000001405.15_GRCh38/seqs_for_alignment_pipelines.ucsc_ids/GCA_000001405.15_GRCh38_no_alt_analysis_set.fna.gz}{\texttt{GCA\_000001405.15}}
    & HPRC HG002 Q100 v1.1 assemblies
      (\href{https://human-pangenomics.s3.amazonaws.com/working/HPRC_PLUS/HG002/assemblies/Q100/pansn/hg002v1.1.mat_MT.PanSN.fa.gz}{maternal}
      and \href{https://human-pangenomics.s3.amazonaws.com/working/HPRC_PLUS/HG002/assemblies/Q100/pansn/hg002v1.1.pat.PanSN.fa.gz}{paternal})~\cite{HansenDwarshuisJiEtAl2026HG002}. \\[.4ex]

    \textbf{Bread wheat}\newline
    Chinese Spring v2.1~\cite{ZhuWangRimbertEtAl2021ChineseSpring}\newline
    \href{https://www.ncbi.nlm.nih.gov/datasets/genome/GCF_018294505.1/}{\texttt{GCF\_018294505.1}}
    & Other cultivar accessions are listed in \texttt{ASSEMBLIES} in
      \texttt{build\_wheat\_chr.sh}~\cite{WalkowiakGaoMonatEtAl2020Wheat}. \\[.4ex]

    \textbf{Barley}\newline
    Morex V3\newline
    \href{https://www.ncbi.nlm.nih.gov/datasets/genome/GCF_904849725.1/}{\texttt{GCF\_904849725.1}}
    & 75 lines in BioProjects
      \href{https://www.ncbi.nlm.nih.gov/bioproject/PRJEB57567}{\texttt{PRJEB57567}} and
      \href{https://www.ncbi.nlm.nih.gov/bioproject/PRJEB58554}{\texttt{PRJEB58554}}~\cite{JayakodiLuPidonEtAl2024Barley}. \\
    \hline
  \end{tabularx}
\end{table}

We use four "pangenomes", each with an annotated reference genome for locating genes and additional genomes for studying within-species variation (Table~\ref{tab:genome-access}).
The SARS-CoV-2 reference spans about 30,000 bases. We selected up to 32 768 complete viral genomes shared by laboratories worldwide during the pandemic.
The human (\textit{Homo sapiens}) collection comprises the 3.1-billion-base GRCh38 reference, assembled from several donors, and the maternal and paternal assemblies of one individual, HG002.
Barley (\textit{Hordeum vulgare}) combines a 4.2-billion-base reference with broad sampling across 76 wild and domesticated lines. Bread wheat (\textit{Triticum aestivum}) has the largest reference at 14.6 billion bases and includes three cultivars, one of which is the reference, Chinese Spring.
Crop pangenomes support studies of traits such as pest resistance and nutritional value.

We use the Vizitig software~\cite{DegardinsPapermanMarchet2026Vizitig} to build bidirected "compacted coloured de Bruijn graphs" from the genomes, and represent in \Cref{table:db-sizes} structural information on these graphs.
The graphs built by Vizitig can be directly
obtained in Zenodo: \cite{data:covid} for SARS-CoV-2, 
\cite{data:human} for human, \cite{data:wheat} for bread wheat and \cite{data:barley} for barley.

\begin{table*}[htbp]
\centering
\caption{Structural parameters of the graphs (above) and some database sizes (below, in GB) of the six graphs of the benchmark.}
\label{table:db-sizes}
\small
\begin{tabular}{@{}lrrrrrr@{}}
\toprule
 & \multicolumn{3}{c}{SARS-CoV-2, number of genomes} & \multicolumn{1}{c}{Human, 3 gnm} & \multicolumn{1}{c}{Bread Wheat, 3 gnm} & \multicolumn{1}{c}{Barley, 76 gnm} \\
\cmidrule(lr){2-4} \cmidrule(lr){5-5} \cmidrule(lr){6-6} \cmidrule(lr){7-7}
 & 128 & 2\,048 & 32\,768 & chr 1 & chr 3B & chr 1H \\
\midrule
Counts &  &  &  &  &  &  \\
nodes & 3.30\,k & 20.2\,k & 69.9\,k & 3.78\,M & 39.6\,M & 106\,M \\
edges & 8.91\,k & 58.6\,k & 251\,k & 12.1\,M & 123\,M & 331\,M \\
diameter {\footnotesize (lower bound)} & 2.44\,k & 3.91\,k & 2.31\,k & 711 & 695 & 1.41\,k \\
colourings & 241\,k & 21.5\,M & 819\,M & 9.91\,M & 100\,M & 3.75\,G \\
annotations & 6.35\,k & 37.3\,k & 89.5\,k & 11.2\,M & 500\,k & 961\,k \\
sequences {\footnotesize (total bp)} & 164\,k & 863\,k & 3.04\,M & 329\,M & 1.75\,G & 4.25\,G \\
\midrule
Sizes {\footnotesize (in GB)} &  &  &  &  &  &  \\
Original graph {\footnotesize (built with Vizitig \cite{DegardinsPapermanMarchet2026Vizitig})} & 0.012 & 1.00 & 39.3 & 3.94 & 28.2 & 255 \\
CSV size & 0.003 & 0.275 & 11.8 & 1.37 & 11.6 & 83.7 \\
\bottomrule
\end{tabular}%
\end{table*}

\section{Engines}
\label{sec:engines}

\paragraph*{Scope \& Organisation.}
We benchmark relational languages (SQL and Datalog), graph languages (SPARQL and Cypher), and hybrids: SQL/PGQ, and graph algorithms run on top of a database---Neo4j's GDS library and, as a reference point, a Python implementation on top of "SQLite".
For each family, we present the engines, the schema and the main implementation choices, and say why we left other engines out.
Since our work targets bioinformatics, where tools are expected to be freely available and results reproducible, we only consider free and open-source engines.
For every engine and query, we tried several configurations and implementations and kept the best; \Cref{sec:plan-reachability} illustrates this on the "reachability between annotations query".

\subsection{Relational Model: SQL}

\paragraph*{Schema.}
We use the natural schema: a table of nodes ("unitigs") with their ids and sequences; a table of edges, whose primary key is the quadruple (source, target, "left sign", "right sign"); two tables assigning ids to colour and annotation names; and two two-column tables assigning colours and annotations to nodes.

\paragraph*{Engines.} We benchmark \AP""SQLite""---a transactional, light and embedded SQL-based engine---
as well as \AP""DuckDB"", which is also embedded but analytical.
While an obvious choice, \AP""PostgreSQL"" was not included, mostly because (1) it is transactional,
and so we do not expect it to be as efficient as an analytical engine, and (2) it shares the same issue that "SQLite" has regarding recursion, which we 
discuss next.
Notably, while we did not add any index in
"DuckDB"---because it would not use them---we added (1) an index
in "SQLite" on the nodes table, on ids and the \emph{length} of their sequences, to help with the "reachability between annotations query",
and (2) an index on edge targets, to help with the two-sided breadth-first search done
for the "bicoloured bubble query".
We removed key constraints for DuckDB because they prevent it from spilling, as ``ART indexes must currently be able to fit in memory during index creation.'' \cite{DuckDB2026Indexes}.

\paragraph*{Query implementation.}
The main subtlety for implementing our queries is to express the notion
of "bidirected paths" in SQL. This can only be done via recursive queries.
To compute the bidirected paths from a node $u$,
we recursively compute a set of pairs of nodes and "signs". The
table/set is initialised as $\set{\tup{u,+}, \tup{u,-}}$, and iteratively, we
add to this set any $\tup{w,t}$ "st" there is a pair $\tup{v,s}$ in the
set, as well as a "bidirected edge" $v \edge{st} w$ in the graph.
At step $n\in \Np$, this set hence contains all nodes reachable from $u$
by a "bidirected path" of length at most $n$, together with the "right sign" of every such path.
Multiple variations of this principle can be used: the recursive
table can contain extra information (size of the path, total number of nucleotides seen along the path, etc.), or be adapted to
make a two-sided breadth-first search, see \Cref{sec:plan-reachability}.

\paragraph*{SQL's recursion.}
A recursive query iterates a step, starting from an initial table, until a fixpoint is reached.
In "SQLite", each step only sees the rows added at the previous step, one row at a time~\cite{SQLite2025RecursiveCTEs}.%
\footnote{The SQL:1999 standard~\cite{ISO1999SQLFoundation} instead gives each step all the rows added at the previous step at once.}
Hence, to compute the minimal distance from~$u$ to every reachable node, "SQLite" must enumerate all pairs $(v,d)$ such that $v$ is reachable from~$u$ by a path of length~$d$, with $d$ bounded by the number of nodes, and then keep the minimal~$d$ for each~$v$. The intermediate table is thus quadratic; it would be linear if each step could see the whole table computed so far.

\paragraph*{DuckDB's solution.} DuckDB fixes this issue in the SQL
semantics by adding the \texttt{recurring} prefix for recursive queries \cite{DuckDB2026Recurring}: the table \texttt{recurring.<table>} contains not only the newly added 
elements, but all elements computed so far.
This leads to reachability queries that can efficiently be computed in linear time,
as the recursive step can test if a node already occurs in the result before adding a row.
We moreover use another useful DuckDB feature: the \texttt{USING KEY} syntax \cite{DuckDB2026UsingKey}, which allows declaring a key for the recursive table---in our example, the nodes would be used as a key. This proves
most useful for the "reachability between annotations query".
Both constructs originate from Hirn and Grust \cite{HirnGrust2023Fixpoints},
and were implemented in 2025 in "DuckDB" 1.3 \cite{BambergHirnGrust2025UsingKey}. 
"DuckDB" 2.0, released in October 2026, enriches the semantics: we hence wrote our 
queries for both versions 1.5 and 2.0.

\paragraph*{Diameter estimation.}
We bound the number of iterations of recursive queries by twice the number of nodes, one per sign. This makes SQL queries inefficient, but cannot be improved: since our queries restrict paths (by annotations, colours, etc.), the bound must exceed the diameter of \emph{every} subgraph, not only that of the whole graph, and on our datasets this bound turned out to be within a few percent of the total number of nodes.

\subsection{Relational Model: Datalog}

\paragraph*{Schema \& Engine.}
We use the same schema for Datalog as we did for SQL engines. We use Soufflé
\cite{JordanScholzSubotic2016Souffle,ScholzJordanSuboticEtAl2016ProgramAnalysis} as the 
sole Datalog engine in this benchmark, which exists in two modes: interpreted, or 
compiled. Only the compiled version is benchmarked here, where queries are compiled to
parallelised C++ programs that store working tables in memory. When presenting results, compilation time will be included in the total query execution time.

\paragraph*{Subsumption in Soufflé.}
Since Datalog is designed to express recursion, our queries are easy to write in Soufflé. Recursion with a counter can produce infinitely many results; Soufflé handles this with \AP""subsumption""~\cite{Souffle2026Subsumption}, which generalises the \texttt{USING KEY} mechanism of "DuckDB": it states that when some tuple is added to a relation, any tuple of a given shape is removed.
For instance, given an \texttt{edge} relation, the first two rules below compute all pairs $(v,d)$ such that some walk of length~$d$ leads from node~0 to~$v$. This set is infinite as soon as a cycle is reachable from node~0. The third rule, a subsumption constraint, states that \texttt{dist(u,d1)} is subsumed by \texttt{dist(u,d2)} when \texttt{d2 < d1}, which makes the output finite on every finite graph.
\begin{quote}\ttfamily
	dist(0,0).\\
	dist(v,d+1) :- dist(u,d), edge(u,v).\\
	dist(u,d1) <= dist(u,d2) :- d2 < d1.
\end{quote}
Subsumption is crucial to our implementation of "reachability between annotations".

\paragraph*{Representing Paths.}
The main difficulty caused by Soufflé's version of Datalog is that it has no native type for paths, or more generally for arrays or lists. It supports recursive data types,
and so one can define\\
\indent
\texttt{.type numberList = [head: number, tail: numberList]}.\\
However, it cannot define an arbitrary predicate expressing the 
fact that an arbitrary number is part of an arbitrary list
because of the constraint that variables must be \emph{grounded}.
It makes this type hardly usable, and so we encode paths inside strings---a trick also used in SQLite---,
and use string functions to mimic list concatenation and membership.

\paragraph*{Other Engines?}
As we will see in \Cref{sec:results}, Soufflé does not "scale", as its working table must fit in memory. However, no widely used Datalog engine both spills to disk and offers a subsumption-like mechanism: CozoDB~\cite{Hu2023CozoDB} aggregates along semi-lattices but holds intermediate results in memory, while Logica~\cite{SkvortsovXiaLudascher2024Logica} transpiles to SQL, and so can spill to disk, but only ensures finiteness by bounding the number of recursion steps. We hence restrict the benchmark to Soufflé.

\subsection{RDF Triple Store}

\paragraph*{Schema.}
The RDF graph of a pangenome contains four types of nodes.
\emph{Colour nodes} and \emph{annotation nodes} represent colours and annotations, respectively.
\emph{Unitig nodes} have the nucleotide sequence as a property, and may have any number of colours and annotations.
\emph{Unitig port nodes} capture the bi-directional graph structure.
They represent pairs $\tup{u,+}$ or $\tup{u,-}$ for unitig nodes $u$, and are related to each other by a successor relation.
More precisely, the "bidirected edge" $\tup{u,v,s,t}$ is encoded by a successor edge from $\tup{u,s}$ to $\tup{v,t}$.

\paragraph*{Engines.}
We benchmark the SPARQL-based engines \AP""Virtuoso""\footnote{Version 7.2.17.3243-pthreads as of May 7 2026 (c4fd28e38e), compiled for Linux (x86\_64-generic\_glibc25-linux-gnu)} \cite{ErlingMikhailov2009Virtuoso} and ""QLever""\footnote{version 0.6.0} \cite{BastBuchhold2017QLever}.
While a number of relational engines expose relational data through virtual RDF graphs backed up by logical views, we chose to consider only native RDF engines.\footnote{Strictly speaking, Virtuoso is backed up by a relational database, but it provides native RDF storage and SPARQL support out of the box.}
SPARQL property paths cannot test conditions on the intermediate nodes of a path, so neither "reachability between annotations" nor "bicoloured bubble" can be expressed with SELECT queries alone. The former could be obtained by materialising the relevant subgraph with INSERT statements, but not the latter, which outputs the paths themselves.
To our knowledge, "Virtuoso" and "QLever" are the only RDF engines that provide these features as extensions---transitive queries~\cite{OpenLink2026VirtuosoTransitivity} and path search~\cite{QLever2026PathSearch}, respectively. We benchmark them without INSERT statements.

\paragraph*{Query implementation.}
The "simple bubble" query, a conjunctive query with aggregation, is close to its SQL version; path queries were much harder.
In "QLever", we found a bug, which we reported to the developers, and "reachability between annotations" required a materialised view, another QLever-specific extension.
In "Virtuoso", transitive queries behave unexpectedly when joined with other subqueries or combined with filters. These may be known bugs, fixed in the development branch~\cite{OpenLink2026VirtuosoNews}; we will test this before filing a report. We tried several equivalent formulations of "reachability between annotations" until one returned the expected result.

\subsection{Property Graphs}

\paragraph*{Engines.}
We benchmark \AP""Neo4j"" (Community Edition), the most popular property graph
engine, which introduced the Cypher language \cite{FrancisGreenGuagliardoEtAl2018Cypher}. Since Neo4j is transactional, we
also include an analytical engine, \AP""LadybugDB"" \cite{LadybugDB2026GraphDatabase}, which is derived from the unmaintained engine Kùzu \cite{FengJinChenEtAl2023Kuzu}.

\paragraph*{Representing bidirected paths.}
In "coloured bidirected graphs", a "bidirected path" requires the "right sign" of each edge to equal the "left sign" of the next. This condition on consecutive edges cannot be expressed in "LBug"'s or "Neo4j"'s Cypher, nor in GQL~\cite[\S~6.2]{GheerbrantLibkinPeterfreundEtAl2025GQL}. Since signs take finitely many values, it could be encoded by a (tedious) regular expression in "Neo4j" and GQL, but not in "LBug", which only supports single edges or bounded recursion.
We therefore store the "bidirected graph" as its \AP""signed bigraph"": every node $u$ is duplicated into $\tup{u,+}$ and $\tup{u,-}$, and each "bidirected edge" $u \edge{st} v$ becomes a directed edge $\tup{u,s} \to \tup{v,t}$. There is then a "bidirected path" from $u$ to $v$ "iff" there is a directed path from $\tup{u,s}$ to $\tup{v,t}$ for some signs $s,t$. In "LBug", unbounded recursion is again replaced by a graph-dependent upper bound, as in SQL.

In "LBug", the "reachability between annotations query" then filters paths of the "signed graph" on the fly, and asks for a \texttt{WSHORTEST} path among them.%
\footnote{The semantics of this keyword was broken when nested with filters, as we do, and was fixed a few weeks before this work was done~\cite{LadybugDB2026Issue680}.}
Since \texttt{WSHORTEST} only supports edge weights, we also store sequence lengths on the edges, duplicating this attribute of "unitig" nodes.
"Neo4j" cannot natively compute weighted shortest paths, so we collect all trails and keep the lightest. Its documentation~\cite{Neo4j2026ShortestPaths} recommends the Graph Data Science (GDS) library~\cite{Neo4j2026GraphDataScience} instead, which we present below.

\subsection{Hybrid Models}

\paragraph*{GDS/Neo4j}
Neo4j's GDS library extends Neo4j with procedural graph algorithms: we hence
consider it to be a hybrid solution between graph databases and procedural algorithms. For instance, we implement the "reachability between annotations query" by defining, in Cypher, a subgraph (that depends on the "blocked annotations") and a weight function over edges (depending on the sequence length of an incident "unitig"), and then calling Dijkstra's algorithm on this weighted graph. Similarly, the "bicoloured bubbles query" eventually calls Yen's algorithm to obtain all paths of interest.

\paragraph*{NetworkX/SQLite.}
For comparison with GDS/Neo4j, we include a home-made hybrid, \AP""NetworkX/SQLite"": a Python graph class backed by an "SQLite" database, which implements the few methods that NetworkX's algorithms~\cite{HagbergSchultSwart2008NetworkX} rely on (\texttt{degree}, \texttt{successors}, \ldots), each by running a small SQL query (\href{https://github.com/remimorvan/de-bruijn-graphs-benchmark/blob/code/utils/vzgraph.py}{source}).
Being procedural, it is outside the scope of the paper. It serves as a reference point: when an engine is slow on a query, it tells whether the problem itself is hard or the planner fails to optimise it.
This 800-line library is unoptimised, interpreted, and performs many small random reads rather than a few large sequential ones. Its query times are therefore an upper bound on what procedural code can achieve, not a near-optimal time.

\paragraph*{SQL/PGQ}
Lastly, we consider the SQL/PGQ declarative language \cite{ISO2023SQLPGQ,DeutschFrancisGreenEtAl2022PatternMatching}, a hybrid query language that allows one
to write Cypher-like graph queries as subqueries inside SQL.
Given the good performance of DuckDB---see \Cref{sec:results}---, we decided
to use DuckDB's extension that implements SQL/PGQ, called DuckPGQ \cite{TenWoldeSzarnyasBoncz2023DuckPGQ,TenWoldeSinghSzarnyasEtAl2023DuckPGQ}.
However, DuckPGQ cannot output all trails or paths between two nodes: it returns at most one path for each pair of endpoints \cite{DuckPGQ2026Quantifiers}.
While the SQL/PGQ standard allows it \cite{DeutschFrancisGreenEtAl2022PatternMatching}, to the best of our knowledge no open-source SQL/PGQ engine implements this semantics.
In particular, since the "bicoloured bubble query" outputs every coloured path
between two endpoints, it cannot be expressed with the graph pattern matching of the open-source SQL/PGQ engines we know of, but only with recursive SQL.

\section{Case Study: Evaluation Strategies for Reachability}
\label{sec:plan-reachability}

\begin{table*}[t]
	\caption{How the "reachability between annotations query" is computed by each engine.}
	\label{table:plan-reachability}
	\begin{tabular}{@{}l p{4.6cm} p{5cm} p{2cm}@{}}
	\toprule
	Engine & Direction & Algorithm family & Virtual nodes \\
	\midrule
	SQLite
		& one-way, from the left
		& Enumerate all and filter
		& no \\
	DuckDB
		& two-way 
		& Bellman--Ford, with early stop
		& no \\
	DuckPGQ
		& one-way, from the left
		& Bellman--Ford, with no early stop
		& yes \\
	Virtuoso
		& one-way, from the left
		& Enumerate all and filter
		& no \\
	QLever
		& one-way, from the left
		& Enumerate all and filter
		& no \\
	LadybugDB
		& one-way, from the left
		& Bellman--Ford, with no early stop
		& no \\
	Neo4j
		& one-way, from the right
		& Enumerate all and filter
		& no \\
	GDS/Neo4j
		& one-way, from the left
		& Dijkstra
		& yes \\
	NetworkX/SQLite
		& two-way
		& Dijkstra
		& yes \\
	Soufflé
		& one-way, from the left
		& Bellman--Ford, with no early stop
		& no \\
	\bottomrule
	\end{tabular}
\end{table*}

In this section, we look at \emph{how} the "reachability between annotations query" is evaluated by each engine: through its query plan for declarative languages, and through the program we wrote---the most efficient of those we tried---for procedural ones. As we will see in \Cref{sec:results}, these evaluation strategies largely determine the query times we observe.

\paragraph*{Recursive SQL is Procedural}
The planners of SQLite and DuckDB do not optimise recursive subqueries, in line with the literature~\cite[\S~5.3]{FejzaGenevesLayaida2024RecursivePlans}\cite{RiveraCorreaRiedewald2026PathQueries}: performance depends heavily on how the query is written, "eg" as a one-way search (from the source only) or as a two-way search (from the source and target, in parallel).

\paragraph*{Evaluation Strategies}
\Cref{table:plan-reachability} classifies the evaluation strategies of the "reachability between annotations query" along three axes, which explain the main differences between engines.

First, the different strategies differ in the \emph{directions} they consider: some algorithms or plans explore the graph by starting from
the nodes annotated with the source "annotation" $a_{\textsf{src}}$,
or from the nodes annotated with the target "annotation" $a_{\textsf{tgt}}$,
or from both extremities, in parallel.
In the worst case, two-way algorithms explore far fewer nodes: if the endpoints are at distance $d$ in a graph of maximum degree $\Delta$, a one-way breadth-first search (BFS) explores up to about $\Delta^d$ nodes before finding a path, against about $2\Delta^{\lceil d/2 \rceil}$ for a two-way BFS.

Second, strategies differ in the \emph{family} of algorithms they use. The most basic one enumerates all paths (from the source, from the target, or from both, depending on the direction), and then discards those that go through a "blocking annotation", keeping only the shortest of the remaining ones.
Less trivial strategies consist in either running Dijkstra's or the Bellman--Ford
algorithm, taking into account, on the fly, the annotation constraints.
For Bellman--Ford, we observe one difference among strategies: whether
they allow for an \emph{early stop}, which consists in, when a path has already been found,
discarding partial paths whose weight cannot be better than this existing path. 

Lastly, our queries ask for reachability between families of nodes---namely those annotated with $a_{\textsf{src}}$ or $a_{\textsf{tgt}}$---, and not between single nodes.
In some cases, existing algorithms ("eg" Dijkstra in GDS/Neo4j) only accept one node as the source
and one node as the target. To avoid running the algorithm once per pair of endpoints, we can add a \emph{virtual source}, linked to every source node, and a \emph{virtual sink}, linked to every target node, and
run the reachability algorithm on these virtual source and target nodes.
In our experiments, this choice---always ours, never the planner's---improved query times by more than an order of magnitude on some instances.

\paragraph*{Recursive SQL} From a relational perspective, the Bellman--Ford algorithm is perhaps the most natural one as it can be understood in relational terms as iterating joins on the edge tables, which explains why
we wrote the DuckDB query this way. Using the advanced features offered
by DuckDB's recursion, we can actually implement
the early stop condition. On the other hand, the semantics of recursion in SQLite
only allows for an ``enumerate all and filter'' strategy since
new rows cannot be compared to previously computed results: in particular,
we cannot know if a newly found path is shorter than all previously found paths.

\paragraph*{Graph Queries} The ``enumerate all and filter''
strategy employed by Neo4j and the 
RDF engines (Virtuoso and QLever) highlights the structural limitations of the Cypher
and SPARQL languages and their lack of commutativity/compositionality. For instance, in Neo4j's
Cypher, while it is always possible to compute all paths and then filter them given a 
condition, it is not always possible to restrict this computation to only consider
potentially satisfying paths---the typical example is that ``edge-monotonic paths'' cannot be expressed by path patterns of the recently standardised graph language GQL \cite[Thm.~6.2]{GheerbrantLibkinPeterfreundEtAl2025GQL}, and the workaround available in Neo4j's Cypher---enumerating all paths, then removing those that are not monotonic---does not scale \cite[\S~7]{GheerbrantLibkinPeterfreundEtAl2025GQL}.
Note moreover that all graph engines' planners use a one-way search whose starting
extremity is always the same. We believe this to be caused by a limitation
of the query planner, and discuss its repercussion on the benchmark results
in the next section.

\section{Results}
\label{sec:results}

\subsection{Benchmark}

\begin{figure*}[htbp]
	\centering
	\includegraphics[width=\linewidth]{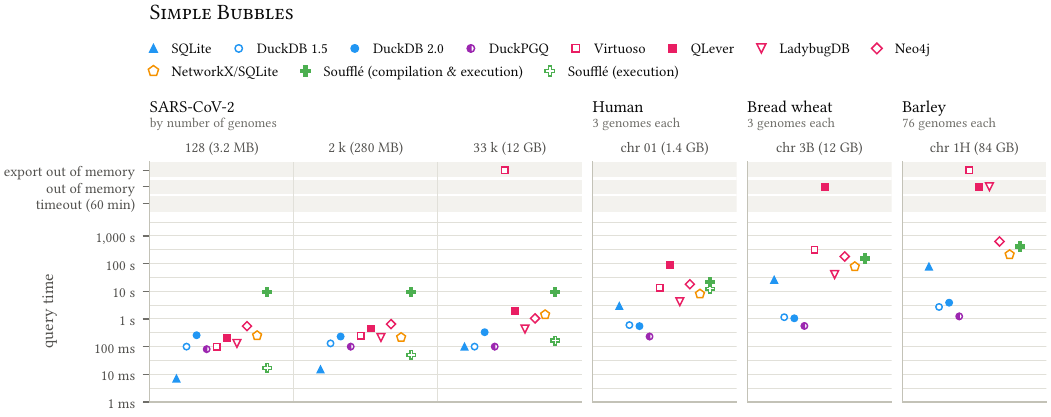}
	\includegraphics[width=\linewidth]{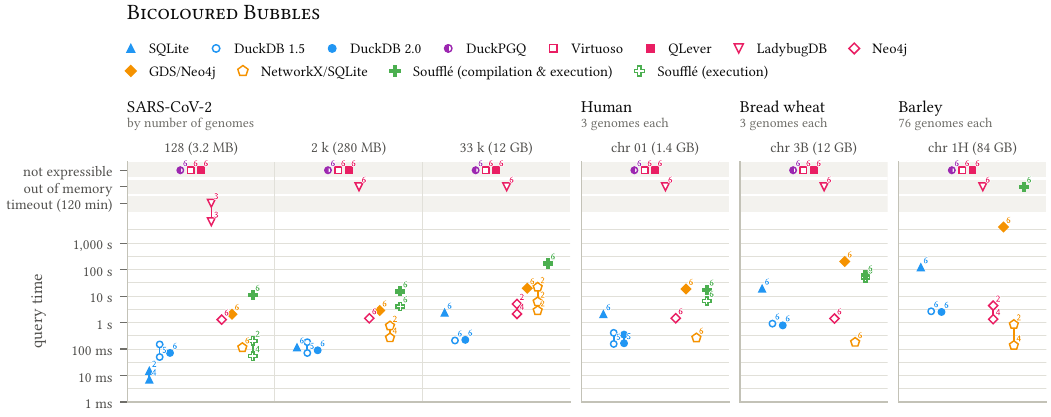}
	\caption{Query times of the "simple bubble" and "bicoloured bubbles" queries on six "pangenome graphs".}
	\label{fig:results-bubbles}
\end{figure*}

\begin{figure*}[htbp]
	\centering
	\includegraphics[width=\linewidth]{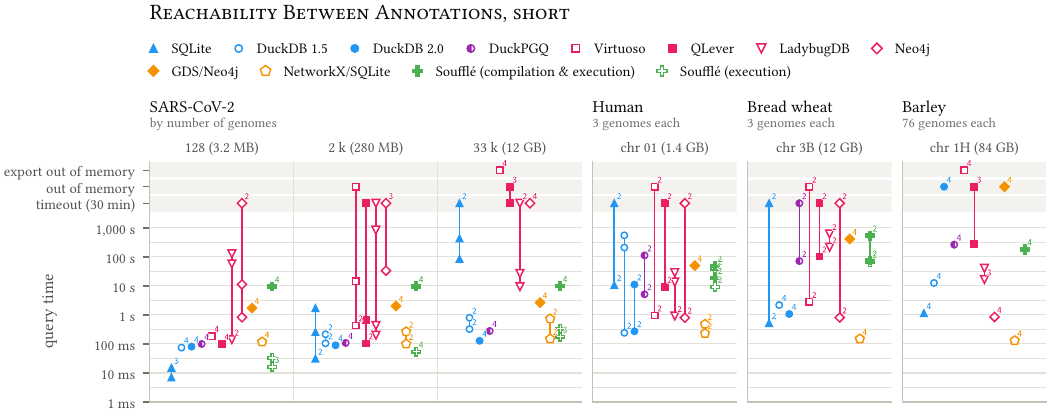}
	\includegraphics[width=\linewidth]{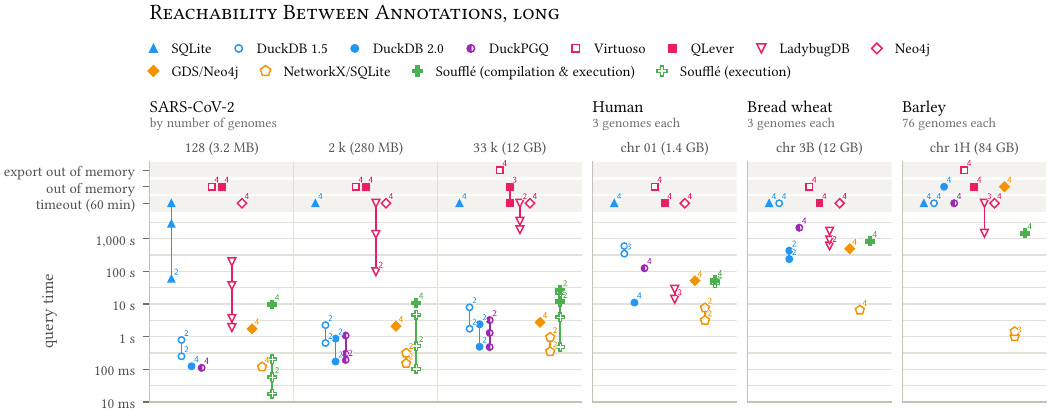}
	\includegraphics[width=\linewidth]{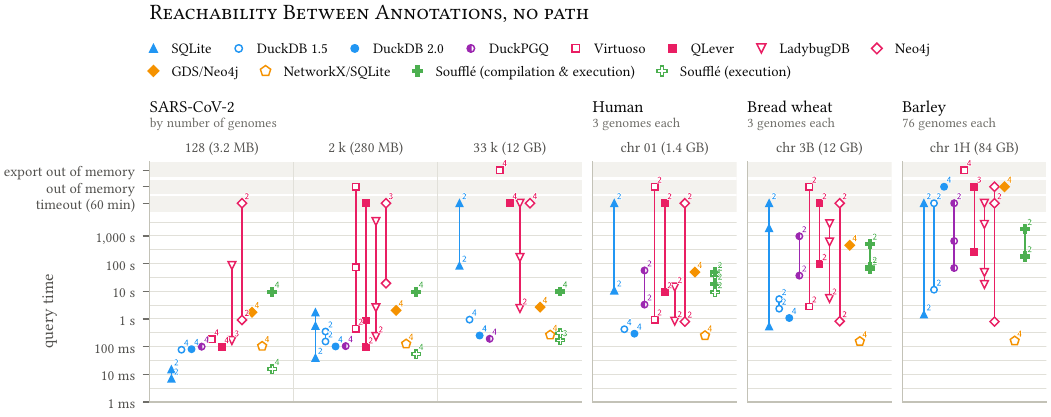}
	\caption{Query times of the "reachability between annotations query" on six "pangenome graphs", split by parameter category.}
	\label{fig:results-reachability}
\end{figure*}

\emph{Setup.} The benchmark was run on nodes of granite, a cluster on the Nancy site of Grid'5000. Each node was capped at 64\,GB of memory and 32 CPUs, and the cache was evicted between query runs. The output of the queries was retrieved, sorted and hashed, so that we could check that the results were consistent among engines.

\emph{Parameters.}
The two parametrised queries ("reachability between annotations" and "bicoloured bubbles@@query") are symmetric in their source and target parameters, due to the intrinsic symmetry of "bidirected graphs". Formally,
\[
\lBrack \queryRBA \rBrack^{\+G}_{a_{\textsf{src}},a_{\textsf{tgt}},\block}
= 
\lBrack \queryRBA \rBrack^{\+G}_{a_{\textsf{tgt}},a_{\textsf{src}},\block}
\]
for all "bidirected graphs" $\+G$, "annotations" $a_{\textsf{src}}$ and $a_{\textsf{tgt}}$, and sets of "annotations" $\block$, and similarly
for $\queryBB$.
We ran each parameter pair together with its symmetric pair: three pairs for the "bicoloured bubbles query" and, for "reachability between annotations", two pairs in each of three categories: (1) a short path satisfies the query, (2) a path satisfies it but is necessarily long, and (3) no path satisfies it. The "simple bubble query" has no parameters.

\emph{Plots.} In total, we executed 1114 queries, taking 11.3 node-days; \Cref{fig:results-bubbles,fig:results-reachability} show the results. Each graph--query pair has its own plot, in which each run is a point: its colour gives the engine family---SQL engines, relational-graph hybrid, graph engines, procedural graph algorithms over a database-stored graph, and Datalog engines---and its shape the engine. Query times use a logarithmic scale, with consecutive horizontal lines one order of magnitude apart; vertical bars link the points of the same engine, and an exponent gives the number of overlapping points. Failures are shown above all query times: timeouts (from 30\,min to 2\,h, depending on the query), then out-of-memory errors, failed exports and non-expressibility. Each graph's name recalls its total CSV size (see \Cref{table:db-sizes}); \Cref{sec:discussion} summarises these results quantitatively.
The full data is available in \href{https://github.com/remimorvan/de-bruijn-graphs-benchmark/tree/results/2026-12-01-final-bench-vldb-submission}{the project's repository (\texttt{results} branch)}, including precise query times, machine configuration, software versions and the exact queries run.

\subsection{Result Interpretation}

Here, we put the results into perspective with the analysis we did in \Cref{sec:plan-reachability}
on evaluation strategies, and known limitations of the query languages and engines.

\paragraph*{SARS-CoV-2 vs Chromosome Graphs.}
Recall from \Cref{table:db-sizes} that all SARS-CoV-2 pangenomes we
consider here (from 128 to 32 768 genomes) have very few nodes
(up to 70k), edges and annotations. Colourings account for the vast majority of the database
size (820M rows for the largest pangenome).
However, the "reachability between annotations query" does not depend 
on these colourings. On the other hand, while the human chromosome~1 pangenome is
smaller (1.4\,GB "vs" 12\,GB for the largest SARS-CoV-2 pangenome),
it has many more nodes ($\sim$4M; this is explained by the fact that we have fewer genomes and hence fewer colours, but each genome is longer). This explains why, overall, reachability queries tend to be faster
even on the largest SARS-CoV-2 graph than on the smallest chromosome graph.
We could expect to see the reverse phenomenon on the "bicoloured 
bubbles query", namely that the query time largely depends on the total number of colours rather than on the whole database size.
This is however only marginally the case: Soufflé's execution is 1.5 orders of magnitude slower for the largest SARS-CoV-2 graph than for the
smallest chromosome graph, and similarly for NetworkX/SQLite. On the
other hand, SQLite, DuckDB, Neo4j and GDS/Neo4j have query times of the same order of
magnitude on these two graphs. This is probably caused by the 
fact that the query implementations in these engines start by defining 
a subgraph, obtained by restricting the graph to the two colours of interest, and so the total number of colourings only has an influence
on this ``preprocessing'' phase. We believe this highlights a weakness
inside Soufflé's query planner.

\paragraph*{Time Spread.} 
Second, we comment on the spread of the query times observed for different
parameters, even when the engine, graph and parameter family are fixed. This is graphically represented in \Cref{fig:results-reachability} by the coloured vertical lines.
Some engines exhibit a large spread, for instance SQLite is more than two orders of magnitude slower in the worst case than in the best case on the human chromosome~1 pangenome for the ``no path'' parameter family (10.6\,s against a 60\,min timeout).
On the same data, DuckDB (both 1.5 and 2.0), GDS/Neo4j and NetworkX/SQLite show virtually no difference between the best and worst case. We believe
the main explanation is that some parameters have a large set of nodes reachable from the sources without seeing "blocking annotations",
while they have a small set of nodes co-reachable from the targets.
Then, one-way strategies---described in \Cref{sec:plan-reachability}---that start from the sources are inherently inefficient at detecting the absence of paths, because they need
to explore the whole reachable set. On the other hand, one-way strategies that start from the targets are extremely efficient
since they only need to explore the small set of co-reachable
nodes to realise that no path exists. However, the same
strategy applied to the symmetric pair then yields the exact opposite result, and hence, one-way strategies exhibit a large spread of their
query times. On the other hand, the two-way strategy implemented in DuckDB and NetworkX/SQLite is both fast and consistent. The only exception to this dichotomy is GDS/Neo4j, which implements a one-way
strategy but shows consistent query times across parameters: it is probably caused by the fact that most of the time spent by GDS consists in building the subgraph on which Dijkstra's algorithm is run,
rather than actually running it.
\section{Discussion}
\label{sec:discussion}


\begin{table*}[ht]
\centering
\caption{Overview of the most important criteria for topological queries on "pangenome graphs".
Failures in the slowness columns are timeout (T), out of memory (M), out of memory during the export (EM) and not expressible (NE).}
\label{table:overview-criteria}
\begin{tabular}{@{}llcccccccccc@{}}
	\toprule
	\multirow{2}{*}[-2.2pt]{Language} &
		\multirow{2}{*}[-2.2pt]{Engine} &
		\multirow{2}{*}[-2.2pt]{Declarative} &
		\multirow{2}{*}[-2.2pt]{\begin{tabular}{@{}c@{}}Homog.\\in and out\end{tabular}} &
		\multirow{2}{*}[-2.2pt]{\begin{tabular}{@{}c@{}}Native\\arrays/paths\end{tabular}} &
		\multicolumn{3}{c}{"Slowness" (bubbles)} &
		\multicolumn{3}{c}{"Slowness" (reachability)} &
		\multirow{2}{*}[-2.2pt]{"Scalable"} \\
	\cmidrule(lr){6-8} \cmidrule(lr){9-11}
	& & & & &
		Q1 & median & Q3 &
		Q1 & median & Q3 & \\
	\midrule
	\multirow{2}{*}{SQL} &
		SQLite &
		\multirow{2}{*}{\bad{\footnotesize\begin{tabular}{@{}c@{}}in theory, but\\not in practice\end{tabular}}} &
		\multirow{2}{*}{\yes} &
		\no &
		\valcol{1.3} & \valcol{12} & \valcol{25} & \valcol{1.3} & \valcol{16\,000} & \valcol{T} &
		\yes \\
	&
		DuckDB 2.0 &
		&
		&
		\yes &
		\valcol{1.0} & \valcol{1.2} & \valcol{2.3} & \valcol{1.0} & \valcol{1.3} & \valcol{5.4} &
		\bof{partially} \\
	\multirow{2}{*}{Datalog} &
		Soufflé \footnotesize{(comp. \& exec.)} &
		\multirow{2}{*}{\yes} &
		\multirow{2}{*}{\yes} &
		\multirow{2}{*}{\no} &
		\valcol{120} & \valcol{310} & \valcol{1\,200} & \valcol{30} & \valcol{84} & \valcol{220} &
		\multirow{2}{*}{\no} \\
	&
		Soufflé \footnotesize{(exec.)} &
		&
		&
		&
		\valcol{34} & \valcol{63} & \valcol{760} & \valcol{1.0} & \valcol{2.2} & \valcol{44} &
		\\
	\midrule
	SQL/PGQ &
		DuckPGQ &
		\yes &
		\no &
		\yes &
		\multicolumn{3}{c}{\valcol{NE}} & \valcol{1.6} & \valcol{8.8} & \valcol{130} &
		\no \\
	\midrule
	\multirow{2}{*}{SPARQL} &
		Virtuoso &
		\multirow{2}{*}{\yes} &
		\multirow{2}{*}{\no} &
		\multirow{2}{*}{\no} &
		\multicolumn{3}{c}{\valcol{EM/NE}} & \valcol{26} & \valcol{M/EM} & \valcol{M/EM} &
		\no \\
	&
		QLever &
		&
		&
		&
		\multicolumn{3}{c}{\valcol{M/NE}} & \valcol{75} & \valcol{T/M} & \valcol{T/M} &
		\no \\
	\multirow{2}{*}{Cypher} &
		LadybugDB &
		\multirow{2}{*}{\yes} &
		\multirow{2}{*}{\no} &
		\multirow{2}{*}{\yes} &
		\multicolumn{3}{c}{\valcol{T/M}} & \valcol{6.3} & \valcol{48} & \valcol{3\,500} &
		\no \\
	&
		Neo4j &
		&
		&
		&
		\valcol{2.3} & \valcol{12} & \valcol{39} & \valcol{1\,500} & \valcol{T/M} & \valcol{T/M} &
		\no \\
	\midrule
	GDS &
		GDS/Neo4j &
		\no &
		-- &
		\yes &
		\valcol{84} & \valcol{140} & \valcol{270} & \valcol{13} & \valcol{65} & \valcol{500} &
		\no \\
	NetworkX &
		Python/SQLite &
		\no &
		-- &
		\yes &
		\valcol{0.34} & \valcol{4.3} & \valcol{14} & \valcol{0.16} & \valcol{0.85} & \valcol{1.6} &
		\no \\
	\bottomrule
\end{tabular}
\end{table*}

Our work on running topological queries over "pangenome graphs" taught us that some features of the query languages and the engines can make the task easier and/or feasible. We discuss these here and, with the help of \Cref{table:overview-criteria}, we give a general assessment of the tested query languages and engines.

Three criteria are related to the syntax and semantics of the query languages.

\emph{Is the language declarative?} Query languages are declarative by 	
		nature: they describe \emph{what} the result should be, and not \emph{how} it should be computed---which is the role of the query planner. Hence, unsurprisingly, most languages we
		studied are declarative. 
		There are three exceptions in Table~\ref{table:overview-criteria}: (1) NetworkX which, as explained earlier, we do not consider to be a suitable query engine and was used only to have a reference point on the query times, (2) GDS/Neo4j, which is Neo4j's procedural library that compensates for the limitations of the Cypher language---we explicitly call Dijkstra and Yen algorithms for our queries---, and (3) SQL engines. One might be surprised that SQL---a well-known declarative language---is listed as non declarative. The reason is that recursion is a barrier for query planners and optimisers, and the query formulation defines how the query will be executed, as discussed in \Cref{sec:plan-reachability} (see also "eg" \cite[\S~5.3]{FejzaGenevesLayaida2024RecursivePlans}\cite{RiveraCorreaRiedewald2026PathQueries}). 
	
	\emph{Are the input and output formats of queries homogeneous?} For instance, inputs and outputs of SQL queries on relational engines are tables, whereas for graph languages Cypher and SPARQL, the input is a graph while the output is a table. Homogeneous inputs and outputs contribute to the compositionality of the language, that is, make it easier to write complex queries by combining simpler ones. We found this to be an important facilitator for expressing the queries.
	
	\emph{Is there a native representation of paths?} This column indicates whether the language proposes an array-like data structure to be used for representing paths.
	This is in particular useful in the owutput of the "bicoloured bubble" query.
	For languages that do not have this feature, we had to encode the resulting paths as strings, which made expressing the query more complicated.

The last two columns of Table~\ref{table:overview-criteria} characterise the engines themselves.

\AP""Slowness"" aims at characterising how much slower an engine is compared to the fastest one, by aggregating all relevant execution times.
Fix a query type---either ``bubble'' for "simple bubbles@@query" and "bicoloured bubbles@@query", or ``reachability'' for "reachability between annotations". Given a graph and a parameter, we consider for an engine the ratio
of the query time taken by this engine, divided by the query time
taken by the fastest engine, called \emph{optimal} (for this parameter).
A value of $1$ means that the engine is optimal, while a value of $10$ means
it is 10 times slower. For a given engine, we consider the list of all these ratios, and sort it. Failures are ordered above all query times.
We then consider the first quartile (Q1), median and third quartile (Q3) of this list. One query type (``bubbles'' or ``reachability'') and one engine
define such a list. The values of the list hence range over queries in the query type, over graphs, and over parameters. 

	In \Cref{table:overview-criteria}, we colour values in green for values $v$ with $v \le 10$, orange for values $v$ with $10 < v \le 100$, and red for values $v$ with $100 < v$. 
	For instance, the purely green line for DuckDB 2.0 indicates that for all jobs, the engine has been at worst 10 times slower than the best engine for that job. 
	The green Q1 value and very high median and Q3 values for SQLite with reachability indicate that SQLite shows very good performance for some queries, and very bad performance for others.
	
	Note finally that not expressible (NE) is used either when the query is not expressible in the corresponding language at all, or, as for Virtuoso and QLever, we were not able to get a reasonable formulation due to possible bugs.
	
	\AP Finally, ""scalability"" indicates whether the engine spills to disk if the working table does not fit in memory, for query execution and for importing the data. A scalable engine would never fail due to OOM. DuckDB is \emph{partially} scalable because it spills everything but indices~\cite{DuckDB2025Issue16229}. For this reason we had to remove the indices while importing the very large Barley datasets in DuckDB.

Our work on this benchmark taught us that none of the tested engines is perfectly fitted for topological queries on pangenome graphs. 
However, DuckDB performs very well even on huge datasets, and seems to be a viable solution. 
Notably, it is a relational (not a graph-based) engine. 
Consequently, it does not include graph primitives, which required writing standard graph algorithms using (not entirely declarative) recursive SQL queries, which can be an obstacle.

On the other side, with a lot of orange and red cells, sit the graph query languages SPARQL and Cypher with the corresponding engines.
Standard SPARQL is not capable of expressing the complex path queries we considered, unless we materialised intermediate results using INSERT statements (which we chose not to do).
The Virtuoso and QLever extensions we tested do not seem to be mature enough for our queries of interest. 
The expressiveness of Cypher is better suited, and writing the queries is simpler due in particular to its declarative nature. 
Unfortunately, none of the tested engines performs well on all the queries.
It seems reasonable to assume that the graph-based engines have not been tested on similar queries with similar workloads, and we hope that our work provides relevant examples for benchmarking, profiling, and eventually improving these engines.

\begin{acks}
	This work was supported by ANR Find-RNA ANR-23-CE45-0003 and ANR Find-RNA\_PERCEE. 
	We also thank Bastien Degardins for directing us to relevant pangenome literature and datasets.
\end{acks}

\begin{ai}
	Generative AI (Claude Opus 5.5, Mistral Medium 3.5 and Mistral Large 4) was used to write the benchmark's code: the harness, the export of the graphs to each engine, and the plots. The schema and queries were designed solely by the authors. AI was also used to explore variations of the existing query implementations in all languages, and to implement the queries in Cypher. The authors reviewed all code and checked that every query returns identical results on all engines. AI was also used to investigate performance differences between engines and to suggest configuration tweaks, but all design decisions were made by the authors. The paper was written by the authors; generative AI was used only for proofreading and minor \LaTeX\ formatting.
\end{ai}


\bibliographystyle{ACM-Reference-Format}
\bibliography{biblio-bio,biblio-dbs,biblio-data}

\end{document}